\documentclass[pdflatex,sn-mathphys-num]{sn-jnl}

\usepackage{graphicx}%
\usepackage{multirow}%
\usepackage{amsmath,amssymb,amsfonts}%
\usepackage{amsthm}%
\usepackage{mathrsfs}%
\usepackage[title]{appendix}%
\usepackage{xcolor}%
\usepackage{textcomp}%
\usepackage{manyfoot}%
\usepackage{booktabs}%
\usepackage{algorithm}%
\usepackage{algorithmicx}%
\usepackage{algpseudocode}%
\usepackage{listings}%
\usepackage[T1]{fontenc}
\usepackage{gensymb}
\usepackage{natbib,hyperref}

\theoremstyle{thmstyleone}%
\theoremstyle{thmstyletwo}%

\theoremstyle{thmstylethree}%

\begin{document}

\title[Article Title]{Panoptes: An open source multi-camera 3D digital image correlation framework for in vivo geometry and deformation measurement}


\author*[1]{\fnm{Roland} \sur{Surlis}}\email{r.surlis1@universityofgalway.ie}

\author[1]{\fnm{Kevin} \sur{Moerman}}\email{kevin.moerman@universityofgalway.ie}

\affil*[1]{\orgdiv{Department}, \orgname{University of Galway}, \orgaddress{\city{Galway}, \country{Ireland}}}


\abstract{Three-dimensional digital image correlation (DIC) is established in experimental biomechanics, but application to whole limb segments is limited by the field of view of a single stereo camera pair and out-of-plane motion during human movement. Extending coverage requires multiple synchronised cameras and a reconstruction workflow capable of combining and tracking material between stereo-pair surfaces. This work presents Panoptes, an open-source, multi-camera 3D DIC framework based on Raspberry Pi High Quality camera modules and StereoPi boards. The framework integrates synchronised image acquisition, hardware and software triggering, and reconstruction across an arbitrary number of stereo-pairs. An existing open-source DIC processing pipeline, MultiDIC, is extended to generate continuous surface meshes, transfer displacement between overlapping stereo-pair reconstructions, and merge these into a single closed surface while preserving measured detail. The framework was demonstrated using sixteen- and twenty-camera configurations, with the latter providing full circumferential limb coverage. Performance was evaluated using rigid-body translations imposed by a micrometre stage and a speckled limb phantom of known geometry. Rigid-body translations were recovered with a mean error of $0.0058 \pm 0.0193$ mm, while phantom geometry was reconstructed with a mean normal surface deviation of $-0.082$ mm. Three in vivo demonstrations comprised forearm pronation–supination, plantar flexion driven by triceps surae contraction, and transtibial residual-limb shape capture. All hardware designs, acquisition software, and processing code are released as open-source resources.}



\maketitle

\section{Introduction}

Digital image correlation (DIC) is a non-contact, full-field optical measurement technique for geometry and deformation \cite{pan_digital_2018,schreier_image_2009}. DIC is increasingly being used in biomechanical testing, since biological tissues and tissue-device interfaces frequently deform heterogeneously and full-field kinematics are therefore valuable \cite{palanca_use_2016,fontalirant_assessment_2026,dubik_time-dependent_2026}. Non-contact measurement approaches are particularly attractive for compliant soft tissues as they negate the risk of altering local mechanics through sensor attachment and can provide full-field results.

For compliant biological surfaces like skin and residual limb soft tissue, three-dimensional (3D) measurement is often essential due to out-of-plane motion and object curvature. Stereo 3D DIC reconstructs time varying shape and motion from at least two calibrated synchronous cameras. Single camera (2D) DIC, by comparison, is intrinsically sensitive to out-of-plane translation and rotation, which can produce biases in calculated in-plane strains \cite{sutton_effect_2008}. This consideration motivates the use of 3D DIC in biomechanics where the region of interest is likely curved, motion is not strictly planar, and where non-contact measurements are favourable. 

This work presents and evaluates Panoptes, an open source multi-camera, 3D DIC hardware and software framework implemented using MultiDIC. The framework is not tied to a particular camera count or spatial arrangement: acquisition, triggering and reconstruction operate over an arbitrary number of stereo-pairs, and the configurations reported here use sixteen and twenty cameras. MultiDIC was introduced as an open source MATLAB toolbox specifically dedicated to multi-view 3D DIC, integrating subset-based correlation (via Ncorr \cite{Ncorr}) with multi-camera calibration \cite{zhang_flexible_2000} and a simple mesh-merging algorithm (see DelaunayZip in \cite{Gibbon}) to form continuous reconstructions from multiple stereo-pairs \cite{MultiDIC}. 

Scaling beyond a single stereo-pair introduces technical challenges around synchronisation and timing verification, and these grow with camera count. Temporal offsets can misrepresent motion across views, introducing inaccuracies and degrading correlation and triangulation. In this work, camera synchronisation is implemented using StereoPi-based acquisition (StereoPi, Limassol, Cyprus) with two triggering routes implemented. A user datagram protocol (UDP) broadcast trigger requires no additional wiring and suits quasi-static work, while a general purpose input output (GPIO) hardware trigger takes the network out of the timing path and leaves only interrupt latency.

Two additions extend the MultiDIC processing pipeline. Regions of poor correlation leave holes in the merged surface which are closed here using an alpha shape method \cite{edelsbrunner_three-dimensional_1994} implemented in the open source Julia package Comodo \cite{moerman_comodojl_2025}. As MultiDIC tracks each stereo camera pair independently from a fixed reference, material that rotates out of the pair's field of view (FOV) is lost to that pair. Displacement is therefore transferred between meshes of overlapping pairs by ray tracing and barycentric interpolation, using the ray to triangle intersection of M\"{o}ller and Trumbore \cite{moller_fast_1997}. This recovers total displacement over larger rotations than any single camera pair can follow. 

System performance is established before the in vivo work. A rigid body translation applied on a micrometre stage provides a direct check, since any strain measured under such motion is error \cite{haddadi_use_2008, jones_good_2025}, and a speckled residual limb phantom of known geometry gives a reference for shape accuracy. Three in vivo cases span different measurement demands. Forearm rotation from pronation to supination is a joint driven displacement on a highly curved surface that involves enough rotation to carry material between camera pairs. Plantar flexion tests a muscle driven deformation, where contraction of the triceps surae bulges the muscle belly and expands the posterior leg transversely \cite{dick_geometric_2018}. Comparable optical work on the lower limb has measured foot surface strain during gait \cite{ito_dynamic_2017}. The third case is the shape capture of a transtibial residual limb, where surface geometry has been used in clinical and manufacturing workflows for socket design \cite{lee_clinical_2024, ngan_evaluating_2022, dickinson_finite_2017}. Multi-camera 3D-DIC systems have been demonstrated previously \cite{shao_camera_2018}, including camera-ring systems for residual limb shape and deformation \cite{solav_framework_2019}, and mirror-assisted panoramic arrangements \cite{chen_vivo_2020, ge_mirror-assisted_2021}. Considered together, the forearm rotation, plantar flexion, and residual limb demonstrations show that the proposed framework can recover full-field geometry and deformation information across local joint motion, dynamic soft-tissue contraction and clinically important surface mapping. Panoptes differs in three respects: it provides a camera-count-agnostic acquisition and reconstruction framework assembled from commodity Raspberry Pi HQ module, demonstrated here in configurations of sixteen and twenty cameras, the latter giving 360\degree{} coverage; it documents and releases two triggering routes; and it extends the MultiDIC pipeline with alpha-shape surface closure and inter-pair displacement transfer that together extend the trackable rotation range beyond the field of view of any single stereo-pair. Both the hardware and software are released as open source resources \cite{panoptes_2026}.

\section{Materials and Methods}
\subsection{Reference hardware implementation}
\label{DIC_hardware_setup}

\begin{figure}
    \centering
    \includegraphics[width=\textwidth]{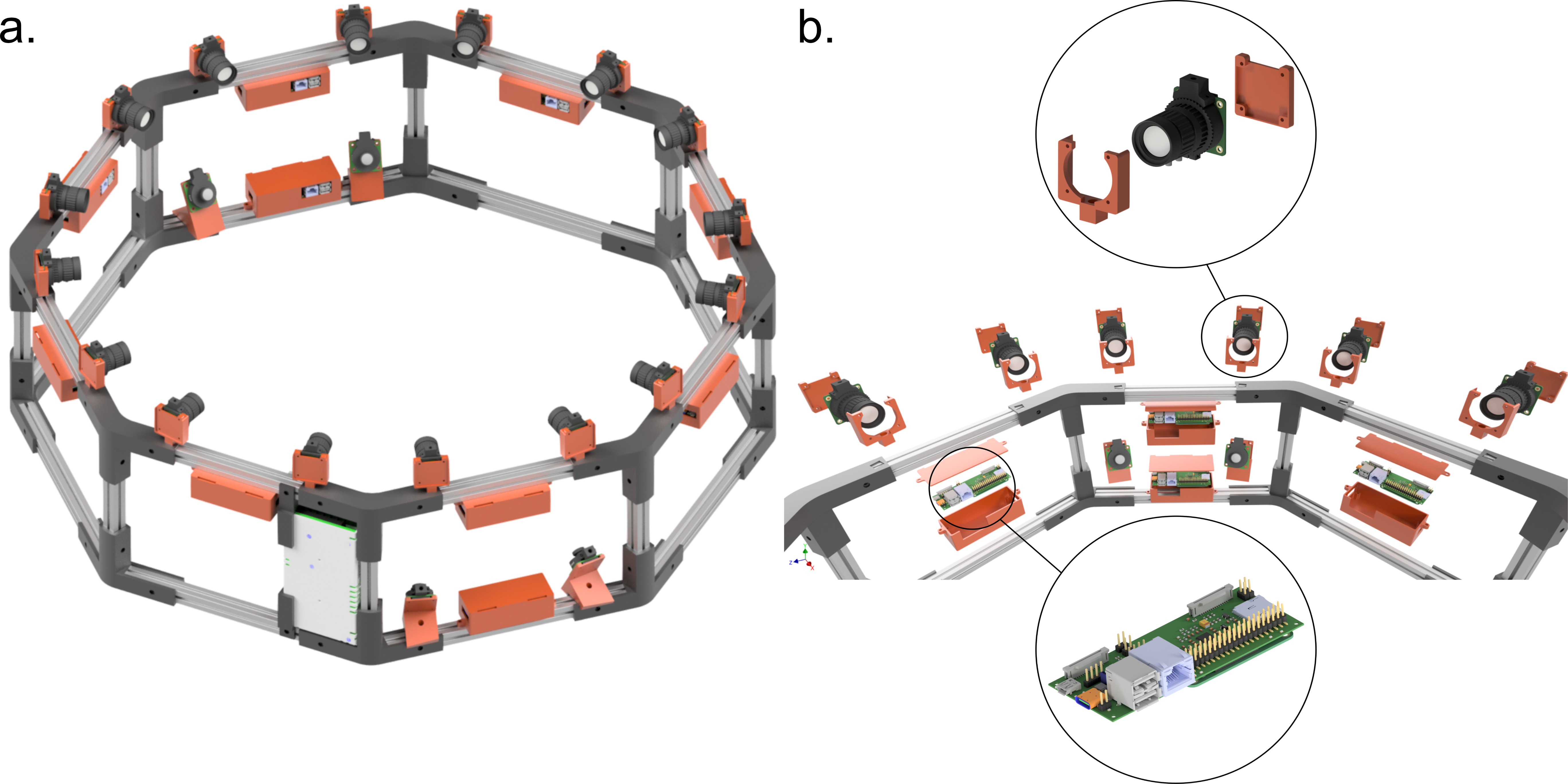}
    \caption{Reference hardware implementation of the Panoptes rig. (a) Rendered CAD assembly showing the octagonal aluminium extrusion frame with 3D printed corner brackets and the arrangement of twenty Raspberry Pi HQ camera modules across two tiers. Cameras are angled inward toward the measurement volume, with adjacent modules positioned to give overlapping fields of view, and 3D printed enclosures house the StereoPi controller boards, each driving a stereo-pair. (b) Exploded detail view of one section of the frame, illustrating how the camera modules and controller enclosures mount to the extrusion. Upper inset: exploded view of a single camera module, comprising the printed backing plate, the Raspberry Pi HQ camera and lens, and the front clamp. Lower inset: detail of a single StereoPi board, which provides synchronised dual-camera capture via UDP broadcast or GPIO hardware triggering.}
    \label{fig:MultiRigExploded}
\end{figure}

The framework places no constraint on the number of cameras or their placement. Each StereoPi unit drives one stereo-pair and operates independently of the others, so a system is extended or reduced by adding or removing units, and the reconstruction workflow of Section~\ref{DigitalImageCorrelationMethods} accepts whatever set of stereo-pair results. The implementation described here, and shown in Fig.~\ref{fig:MultiRigExploded}a, uses twenty cameras arranged for full circumferential coverage of a limb; the subset of sixteen upper cameras was used alone for the experiments in Table~\ref{tab:dicparams} that did not require distal imaging. The system comprises Raspberry Pi High-Quality camera modules (Raspberry Pi Ltd., Cambridge, UK), each incorporating a 12.3 MP Sony IMX477R sensor ($4056 \times 3040$ pixels). Sixteen cameras were mounted along the top rail of the frame and fitted with 6 mm wide-angle lenses (CGL Electronics Co. Ltd., Hong Kong, China), while four M12-mount Raspberry Pi High-Quality camera modules were positioned along the bottom rail and fitted with 7.7 mm wide range lenses (EDATEC, Shenzhen, China). Each camera is connected via a ribbon cable to a StereoPi board (see lower inset in Fig.~\ref{fig:MultiRigExploded}b) for synchronised image acquisition. A Raspberry Pi Compute Module 4 (Raspberry Pi Ltd., Cambridge, UK) (quad-core ARM Cortex-A72, 4 GB RAM) is used in conjunction with each board for image capture and processing. Real-time stereoscopic image capture, storage, live streaming and processing are all possible with this configuration. Custom mounts and enclosures were printed on a Prusa MK4 (Prusa Research, Prague, Czech Republic) to house the camera modules and boards. The CAD files are publicly accessible on GitHub \cite{panoptes_2026}. Images were acquired at $4056 \times 3040$ pixels and stored as PNG, giving an image scale of approximately 10 px/mm. Illumination was provided by a 5 m 24 V COB LED strip (LAP, Kingfisher International Products B.V., Amsterdam, Netherlands) adhered directly to the top rail of the frame and run continuously around its perimeter.

\subsection{Image acquisition workflow}
Synchronised image acquisition across all twenty cameras was achieved using two complementary triggering approaches.

A UDP based software trigger was developed to broadcast a simultaneous capture command across all StereoPi boards over the local network, providing a practical and flexible acquisition mode. However, network communication introduces variable transmission and processing delays, which can result in non-deterministic trigger timing. A hardware trigger was also implemented via the GPIO pins to reduce latency and timing variability. Two GPIOs were used on each StereoPi board: \texttt{GPIO3} to react to the falling edge of the trigger signal, and \texttt{GPIO4} to drive the line low when initiating the capture from software. This configuration allowed each board to share the trigger without conflict. One StereoPi board was designated as the controller trigger source, with all remaining boards configured as nodes. When a synchronisation wire is driven low, a hardware interrupt is detected and the \texttt{SIGUSR1} signal is sent to \texttt{raspistill}, the Raspberry Pi command-line camera capture utility, to initiate capture. A debounce was applied afterwards to avoid retriggering on signal ripple. The synchronisation programs were added to the startup scripts on each board to ensure automatic initialisation.   

\subsection{Digital image correlation methods} \label{DigitalImageCorrelationMethods}
All DIC analyses in this work were performed using MATLAB (R2024a, MathWorks, USA) and the open source toolbox MultiDIC \cite{MultiDIC}. MultiDIC offers multi-camera based stereo 3D DIC. It integrates the 2D-DIC open source software Ncorr \cite{Ncorr} with the bundle adjustment (BA) algorithm from the MATLAB computer vision toolbox \cite{VisionToolbox}, and MultiDIC's Direct Linear Transformation (DLT) \cite{abdel-aziz_direct_2015} algorithm to produce the reconstruction of 3D surfaces from the stereo images. MultiDIC features post processing and visualisation based on the open source MATLAB toolbox GIBBON \cite{Gibbon}. In the present study additional post-processing tools are provided which are implemented in the Julia language which feature functionality from the Comodo \cite{moerman_comodojl_2025} Julia package. All software methods are shared open source and are available in the GitHub repository \cite{panoptes_2026}. 

\subsubsection{Correlation algorithm}
DIC uses subset based correlation algorithms to analyse the displacement of surface patterns. Within each subset, the deformation is assumed to be homogeneous, and the motion of each subset is tracked in the deformed image. In Ncorr, subsets are described as circular groups of pixels centred on integer pixel positions within the reference configuration. The mapping of points from the reference to the current configuration is modelled using a first order linear transformation, and Ncorr employs the inverse compositional Gauss-Newton method as the non-linear optimiser \cite{Ncorr}. Reliability guided propagation is used to propagate the analysis across the region of interest from seed points identified by the user. A full description of the subset transformation formulation and correlation cost function applied by Ncorr is provided in Surlis et al. \cite{surlis_3d_2026}. 

\subsubsection{Camera calibration and reconstruction}
For a given stereo-pair, each camera is described by a projection model mapping a 3D world point $\mathbf{P}(X,Y,Z)$ to its image coordinates $\mathbf{I}(x_p, y_p)$ via intrinsic parameters (focal lengths $f_x$, $f_y$, principal points $\mathbf{C_x}$, $\mathbf{C_y}$, and distortion coefficients) and extrinsic parameters (rotation matrix $\mathbf{R}$, and translation vector $\mathbf{T}$) \cite{MultiDIC}. Intrinsic parameters and lens distortion coefficients were estimated for each camera from images of a $10 \times 7$ checkerboard pattern (20 mm squares) using the MATLAB Computer Vision Toolbox \cite{VisionToolbox}. The distortion model comprised three radial ($k_1$, $k_2$, $k_3$) and two tangential ($p_1$, $p_2$) coefficients, refined by nonlinear least-squares minimisation of the reprojection error. Image point coordinates were undistorted using these coefficients prior to DLT reconstruction. All cameras simultaneously imaged a non-planar cylindrical calibration object bearing 180 points ($1 \times 0.6$ mm rectangles at 20\degree{} spacing). The DLT parameters were derived from this single acquisition and referenced to a common global coordinate system. This enables automatic data merging across all stereo-pairs without additional coordinate transformation steps, and facilitates rapid recalibration should camera poses change during data collection. 16 cameras were distributed around the ring at an angular spacing of 22.5\degree{}, giving a stereo baseline of $185$ mm. In addition, four cameras, in two stereo-pairs were placed on the lower rail of the rig facing upwards, to enable improved distal imaging.

\subsubsection{DIC point and displacement outputs}
\label{DICPointDisplacementOutputs}

For each stereo-pair, the DIC analysis provides, among other quantities, (i) 3D point sets $\mathbf{P}^{(\alpha, \ \beta,\ \gamma)}$ consisting of $n$ vertices, where $\mathbf{P}^{(\alpha, \ \beta,\ \gamma)}_{i}$ denotes the position vector of point $i$ in state $\alpha$ (e.g. moment in time), with $\beta$ denoting the reference state for the DIC analysis, $\alpha, \beta \in [1,k]$, and finally $\gamma$ denoting the camera pair; (ii) triangulated surfaces $\mathbf{S}^{(\alpha, \ \beta,\ \gamma)}$ for each state; (iii) a correlation coefficient describing the quality of correlation at each triangle; and (iv), displacement fields calculated from the correspondence of points between states. 

The notation $\mathbf{A}^{(\alpha, \ \beta,\ \gamma)}$ denotes quantity $\mathbf{A}$ for state $\alpha$ (e.g. a motion state or moment in time) and $\beta$ denotes the reference state used for DIC analysis. Once a DIC analysis is completed, with $\beta$ as the chosen reference state, the per-point displacement vectors are available which are here denoted by $\mathbf{U}^{(\alpha, \ \beta, \ \gamma)}$, and can be defined as: 
\begin{equation}
    \mathbf{U}^{(\alpha, \ \beta,\ \gamma)} = \mathbf{P}^{(\alpha, \ \beta,\ \gamma)} - \mathbf{P}^{(\beta, \ \beta,\ \gamma)}
    \label{eq:displacement_ab}
\end{equation}

The point locations for state $\alpha$ with $\beta$ as the DIC reference state are defined as  

\begin{equation}
    \mathbf{P}^{(\alpha, \ \beta,\ \gamma)} = \mathbf{P}^{(\beta, \ \beta,\ \gamma)} + \mathbf{U}^{(\alpha, \ \beta,\ \gamma)} 
    \label{eq:position_ab}
\end{equation}

If the initial state, ($\beta=1$) is used as the DIC reference state for all subsequent states, the displacement can be defined by:

\begin{equation} 
    \mathbf{U}^{(\alpha, \ 1,\ \gamma)} = \mathbf{P}^{(\alpha, \ 1,\ \gamma)} - \mathbf{P}^{(1, \ 1,\ \gamma)}
    \label{eq:displacement_a1}
\end{equation}

Here $\mathbf{U}^{(\alpha, \ 1,\ \gamma)}$ provides the total displacement of state $\alpha$ directly from the DIC analysis. Similarly the point locations can be expressed as: 

\begin{equation}
    \mathbf{P}^{(\alpha, \ 1,\ \gamma)} = \mathbf{P}^{(1, \ 1,\ \gamma)} + \mathbf{U}^{(\alpha, 1,\ \gamma)} 
    \label{eq:position_a1}
\end{equation}

Since Eqs.~\ref{eq:displacement_a1} and \ref{eq:position_a1} use a single DIC reference state, there is a constant point-to-point and triangle-to-triangle correspondence across all states. 
Note that the reference state $\beta$ for DIC relates to a chosen set of reference images for a given stereo-pair. Only speckles visible in the field of view for this reference data can potentially be correlated. As such, any new speckles that move into the field of view or speckles that leave the field of view cannot be correlated. Therefore, for sufficiently large motions, it may not be possible to correlate the initial reference state with all subsequent states. 
In such cases it may be more appropriate to use the current state $\alpha$ as the reference for the next state $\alpha+1$. In this case the displacements can instead be expressed as: 
\begin{equation}
    \mathbf{U}^{(\alpha+1, \ \alpha,\ \gamma)} = \mathbf{P}^{(\alpha+1, \ \alpha,\ \gamma)} - \mathbf{P}^{(\alpha, \ \alpha,\ \gamma)}
    \label{eq:displacement_a_a-1}
\end{equation}

Here $\mathbf{U}^{(\alpha+1, \ \alpha,\ \gamma)}$ provides the incremental displacements that map points from state $\alpha$ to state $\alpha+1$. Similarly the point locations can instead be expressed as: 
\begin{equation}
    \mathbf{P}^{(\alpha+1, \ \alpha,\ \gamma)} = \mathbf{P}^{(\alpha, \ \alpha,\ \gamma)} + \mathbf{U}^{(\alpha+1, \ \alpha,\ \gamma)}
    \label{eq:position_a_a-1}
\end{equation}

This type of analysis benefits from relatively small displacements, however, as each analysis uses a different reference configuration, the resulting point and triangle sets do not correspond. 

Section~\ref{CumulativeDisplacement} discusses a novel method proposed here to integrate these incremental displacements to provide a total displacement relative to the initial state $\alpha=1$. 

\subsubsection{Deformation and strain computation}
Full-field deformation and strain measurements are computed from the 3D coordinates of the triangular mesh vertices in the reference and deformed configurations using the triangular Cosserat Point Element (TCPE) Method, as implemented in MultiDIC \cite{MultiDIC}. For each triangular face element, the deformation gradient tensor $\mathbf{F}$ is calculated from the positions of the three vertices in both reference and deformed configurations, assuming homogeneous deformation within each element. The right Cauchy-Green deformation tensor $\mathbf{C = F^TF}$ is then computed, whose eigen decomposition produces the squares of the first and second principal stretches $\lambda_1$ and $\lambda_2$ and their associated principal directions $\mathbf{N_1}$ and $\mathbf{N_2}$ in the reference configuration.

The displacement magnitudes for a given state $\alpha$ are derived from:
\begin{equation} 
    \mathbf{M}^{(\alpha, \ \beta,\ \gamma)} = |\mathbf{U}^{(\alpha, \ \beta,\ \gamma)}| 
\end{equation}
such that the displacement magnitude $M^{(\alpha, \ \beta,\ \gamma)}_i$ for point $i$ in state $\alpha$ is given by: 
\begin{equation} 
    M^{(\alpha, \ \beta,\ \gamma)}_i =  |\mathbf{U}^{(\alpha, \ \beta,\ \gamma)}_i| 
    = \sqrt{(U^{(\alpha, \ \beta,\ \gamma)}_{x_i})^2 + (U^{(\alpha, \ \beta,\ \gamma)}_{y_i})^2 + (U^{(\alpha, \ \beta,\ \gamma)}_{z_i})^2} 
\end{equation}

\subsection{Novel DIC post-processing methods}
\subsubsection{Alpha shape based surface improvement} \label{AlphaShapeClosure}
DIC uses image correlation to derive shape and deformation data. However, correlation may become unreliable or be lost entirely as a result of lighting, speckle quality, or simply due to surface curvature or deformation. For example, a boundary may lose correlation when part of the surface moves out of view for one of the cameras or becomes sufficiently curved that correlation is unsuccessful. Poor correlation may also occur within a surface due to local curvature or an unclear speckle appearance. 

The MultiDIC framework returns NaN coordinates for points where correlation is unsuccessful for a particular state. In addition, the current study employed a correlation threshold to discard regions of poor correlation which was implemented by introducing further NaN points. These regions appear as eroded boundary regions as well as holes within the reconstructed surface. The holes are typically small, e.g. correlation was insufficient for just one or a few local points, and such minor erosions and holes were here deemed undesirable. A method was therefore developed to construct new faces across these regions. 

The method uses the following steps. First, each surface is temporarily rotated such that it can be represented in the form $Z=f(X,Y)$ i.e. each coordinate $(X, Y)$ maps to a single $Z$ coordinate. The $Z$ axis is intended to approximate the mean viewing direction of the stereo-pair. As this local system was not directly available from the MultiDIC analysis, it was approximated using the surface's 3rd principal axis $\mathbf{q}_3$ obtained using singular value decomposition. The surface was therefore rotated such that its $Z$ axis aligned with the $\mathbf{q}_3$ direction. 

When the Z coordinate is omitted, this rotated point set can be subjected to 2D re-triangulation methods. A plain Delaunay triangulation would close the holes but would also return the Convex hull for the boundary points, i.e. all concavity of the boundary is lost. Instead, an alpha shape method \cite{edelsbrunner_three-dimensional_1994} was used, following implementation in Comodo. The alpha shape method also forms a Delaunay triangulation of the point set but removes edges at the boundary that are deemed too long thereby permitting some recovery of boundary concavity. The alpha shape probe radius $r_\alpha$ controls the scale of concavity retained. Setting $r_\alpha$ too small would leave holes open, whereas setting it too large would bridge genuine concave boundary features. Here a suitable compromise was obtained by setting $r_\alpha$ to six times the mean point spacing of the surface mesh. 

The alpha shape operation does not add new points, it instead forms new triangles between existing points. Fig.~\ref{fig:PhantomShape}c shows the phantom mesh before and after closure, and the same procedure was applied to the in vivo residual limb reconstruction (Fig.~\ref{fig:ResidualLimbMesh}a). 

\subsubsection{Ray tracing for mapping and averaging between surfaces}
As described in Section~\ref{DIC_hardware_setup}, the camera configuration yields overlapping fields of view. Consequently, for a given state, the reconstructed set of stereo-pair surfaces may contain substantial overlap. The degree of overlap depends on many factors, such as the object size, proximity to the cameras, and the region of interest defined. With the current setup, overlaps of the order of centimetres were typical. 

Overlaps between surfaces reconstructed for the same state are termed spatial overlaps. The overlap resolving method provided with MultiDIC removes such overlapping regions. However, these spatial overlaps represent repeated measurements of the surface geometry and local deformation, and therefore contain potentially valuable information for improving measurement precision. Rather than discarding the information, the present alternative method uses the overlapping reconstructions to obtain averaged measurements instead. 

A second type of overlap may occur between successive states, termed temporal overlap. For example, during motion, a surface region reconstructed for a particular stereo-pair in state $\alpha$, may subsequently be located within the field of view of one or more stereo-pairs in the next state $\alpha+1$. This allows displacement information to be transferred between surfaces and states, even when the same stereo-pair cannot directly correlate the region across the entire motion. 

Two methods are therefore proposed here: (i) averaging of data between overlapping surfaces reconstructed for the same state of motion $\alpha$, exploiting spatial overlap, and (ii) combination and integration of DIC data obtained using different reference states $\beta$, exploiting temporal overlap. Both employ ray tracing between surfaces to establish corresponding point locations and transfer displacement information between overlapping reconstructions. 

Coordinate and displacement data is transferred between overlapping surface meshes by ray tracing and barycentric interpolation. As shown in Fig.~\ref{fig:BarycentricCoordinates}(Appendix~\ref{secA1}), the triangulated surfaces (a)--(c) represent overlapping surface reconstructions of the same specimen region. A ray is cast from the $i$-th point $\mathbf{p}=\mathbf{P}^{(\alpha, \beta_a, \gamma_a)}_i$ of the source surface (a, red), along its outward unit normal $\mathbf{n}$, and intersections with adjacent surfaces are identified. The schematic shows the intersection point $\mathbf{q}$ with surface b (blue), which lies within the triangle defined by vertices $\mathbf{p}_1$, $\mathbf{p}_2$ and $\mathbf{p}_3$. 

The intersection is computed using the formulation of M\"oller and Trumbore \cite{moller_fast_1997}, by solving

\begin{equation}
\begin{bmatrix}
-\mathbf{n} & \mathbf{p}_2 - \mathbf{p}_1 & \mathbf{p}_3 - \mathbf{p}_1
\end{bmatrix}
\begin{bmatrix} t \\ w_2 \\ w_3 \end{bmatrix}
= \mathbf{p} - \mathbf{p}_1
\label{eq:mollertrumbore}
\end{equation}

where $t$ is the ray parameter, representing the signed distance from $\mathbf{p}$ to the intersection along $\mathbf{n}$, and $w_2$ and $w_3$ are the barycentric coordinates associated with the intersected triangle. The remaining barycentric coordinate is obtained as 

\begin{equation}
    w_1 = 1-w_2-w_3
\end{equation}

For an intersection lying within a triangle, all three barycentric coordinates satisfy $w_j \geq 0$ and $\sum_{j=1}^{3}w_j=1$. The intersection point is then calculated as

\begin{equation}
    \mathbf{q} = \sum_{j=1}^{3} w_j \, \mathbf{p}_j
    \label{eq:barypoint}
\end{equation}

The barycentric coordinates therefore provide a means of interpolating quantities defined at vertices of the intersected triangle. For example, if the vertices have associated displacement vectors $\mathbf{u}_j$, the displacement at the intersection is obtained as 

\begin{equation}
    \mathbf{u} = \sum_{j=1}^{3} w_j \, \mathbf{u}_j .
    \label{eq:barydisp}
\end{equation}

For averaging between overlapping surfaces, the above procedure is applied to each point of the source surface and the source data and ray traced quantities are averaged.

To describe the transfer of displacement data between surfaces, a ray tracing operator $\mathcal{R}_{\mathbf{U}}(\mathbf{S}_A, \mathbf{S}_B, \mathbf{U_B})$ is defined, where $\mathbf{S}_A$ and $\mathbf{S}_B$ denote the source and target surfaces, respectively, and $\mathbf{U}_B$ denotes displacement associated with $\mathbf{S}_B$. The operator $\mathcal{R}_{\mathbf{U}}$ returns displacement data $\mathbf{U}_A$ corresponding to the points $\mathbf{P}_A$, obtained by ray tracing from $\mathbf{S}_A$ to $\mathbf{S}_B$ and interpolating the displacement field within the intersected triangles.

\subsubsection{Derivation of cumulative displacement}
\label{CumulativeDisplacement}
When the motion between states is too large for reliable correlation against a single reference state, each state can instead be correlated against its immediate predecessor, yielding the incremental displacements given by eq.~\ref{eq:displacement_a_a-1}. However, because each increment is calculated relative to a different reference configuration, the corresponding point and triangle sets are not directly equivalent between successive states. Consequently, the incremental displacement fields cannot be simply summed. The temporal overlap between successive states is used here to resolve this, by transferring each incremental field onto the surface tracked from the initial state. This provides a common spatial reference on which the incremental fields can be accumulated, yielding the total displacement relative to the initial state, $\alpha=1$.

Each displacement field is stored at the vertices of its own reference configuration. Consequently, the incremental field $\mathbf{U}^{(\alpha,\ \alpha-1,\ \gamma)}$ is defined on $\mathbf{S}^{(\alpha-1,\ \alpha-1,\ \gamma)}$. The ray tracing operator is therefore applied in the configuration of state $\alpha-1$, where the incremental displacement field is defined, to transfer the displacement onto the surface tracked using state 1 as the reference

\begin{equation}
    \mathbf{\Delta{U}}^{(\alpha,\ 1,\ \gamma)} = 
    \begin{cases}
        \mathbf{U}^{(1,\ 1,\ \gamma)} = \mathbf{0} & \alpha=1\\
        \mathbf{U}^{(2,\ 1,\ \gamma)} & \alpha=2\\
        \mathcal{R}_{\mathbf{U}}(\mathbf{S}^{(\alpha-1,\ 1,\ \gamma)}, \mathbf{S}^{(\alpha-1,\ \alpha-1,\ \gamma)}, \mathbf{U}^{(\alpha,\ \alpha-1,\ \gamma)}) & \alpha>2\\
    \end{cases}
\end{equation}

The procedure is evaluated sequentially from $\alpha=1$ to $\alpha=k$. At each step, the points $\mathbf{P}^{(\alpha,\ 1,\ \gamma)}$, which define the source surface $\mathbf{S}^{(\alpha,\ 1,\ \gamma)}$ are updated according to

\begin{equation}
    \mathbf{P}^{(\alpha,\ 1,\ \gamma)} = 
    \begin{cases}
        \mathbf{P}^{(1,\ 1,\ \gamma)} & \alpha=1\\
        \mathbf{P}^{(2,\ 1,\ \gamma)} & \alpha=2\\
        \mathbf{P}^{(\alpha-1,\ 1,\ \gamma)} + \mathbf{\Delta{U}}^{(\alpha,\ 1,\ \gamma)} & \alpha>2
    \end{cases}
\end{equation}

The total integrated displacement relative to the initial state is consequently given by
\begin{equation}
    \mathbf{U}^{(\alpha,\ 1,\ \gamma)} = \sum_{i=2}^{\alpha}{\mathbf{\Delta{U}}^{(i,\ 1,\ \gamma)}} ,
\end{equation}
The point and triangle correspondence of the initial reference state is thereby retained across the full motion, and the trackable range of motion is no longer limited to the field of view of any individual stereo-pair. However, because $\mathbf{U}^{(\alpha,\ 1,\ \gamma)}$ is obtained by accumulating the incremental displacement fields over successive DIC states, it is subject to error accumulation. 

\subsubsection{Single merged surface reconstruction} \label{SingleMergedSurfaceReconstruction}
Many applications require a single merged surface with controllable triangle element quality and density, including finite element-based prosthetic socket design \cite{lee_clinical_2024}, which is of interest to the authors. In this paper a merged surface reconstruction method suitable for the topology of the residual limb is presented. As such, the residual limb data featured here are used to demonstrate this capability.  

\begin{figure}
    \centering
    \includegraphics[width=0.75\columnwidth]{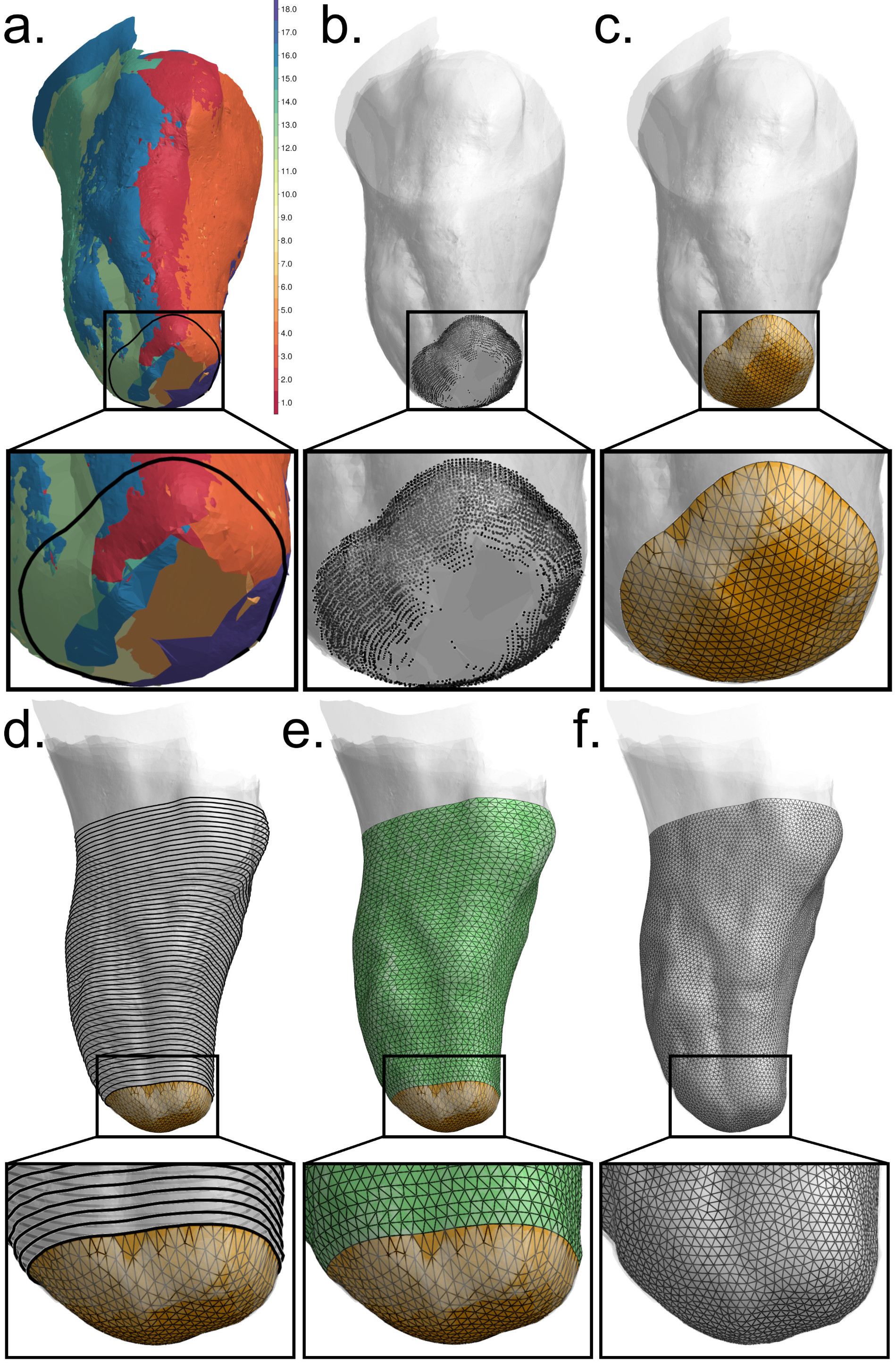}    
    \caption{Construction of a single merged surface from the per stereo-pair reconstructions. (a)--(c) Closure and meshing of the distal end cap: the set of surfaces, shown in different colours per camera pair, is sliced at the distal end to give the continuous boundary curve (a), an averaged distal point set is constructed by ray tracing along the $Z$-axis (b), and these points are used to fit a closed surface using natural neighbour interpolation (c, orange). (d)--(f) Closure and meshing of the main body: regularised slice curves are created at a desired density (d), the slice curves are joined to form a continuous surface (e, green) which shares nodes with the distal end cap (orange), and Geogram-based remeshing with back ray tracing produces the final regular, high quality triangulation (f). Insets show magnified views of the distal region.}
    \label{fig:MergedSurface}
\end{figure}

The surface construction method is implemented in Julia using the Comodo package \cite{moerman_comodojl_2025}, and the code is shared open source in the Panoptes repository \cite{panoptes_2026}. 
First, the DIC outputs obtained using MultiDIC are imported. These include the triangular surface elements, vertices, and the point displacements for all surfaces. Each surface was obtained from a particular camera pair. As shown in Fig.~\ref{fig:MergedSurface}a, these surfaces are displayed in different colours. The data was filtered to retain faces with a correlation coefficient lower than 0.4. Potentially eroded boundary features and holes were then treated using the aforementioned alpha shape based surface improvement (see Section~\ref{AlphaShapeClosure}). The surfaces were then centred on the overall centroid. After centring, they were rotated such that their first principal axis, which largely follows the leg's length direction, aligned with the $Z$-axis. The first principal direction was identified using singular value decomposition of the coordinate set. Following this centring and alignment, the surfaces were translated so that the lowest point had a $Z$-coordinate of 0. 
As shown in Fig.~\ref{fig:MergedSurface}a, the distal end, given its curved nature relative to the cameras, may be incomplete. In addition, the surfaces obtained from the different camera pairs have varying degrees of spatial overlap. To resolve the resulting gap and form a single surface for the distal end from the overlapping surfaces, a three step procedure was followed. 

The first step was to find a continuous curve defining the upper boundary of the distal end cap. This was found by slicing all surfaces (see Comodo's \texttt{trisurfslice} function) at a specified height. Here 20 mm from the lowest point was sufficient to extend beyond the gap. The slicing operation produced a set of partial curves, one for each camera pair. These were merged into a single continuous curve by obtaining the boundary of the alpha shape of the combined curve points (probe radius of 3 mm used here). The continuous curve was then sampled to have a desired point spacing of 3 mm, resulting in the solid black curve shown in Fig.~\ref{fig:MergedSurface}a. 

In the second step, a 2D point set was created for the distal cap by retaining only the $X$ and $Y$ coordinates within the distal cap region. An averaged $Z$ coordinate was obtained by ray tracing at these points and along the $Z$-axis towards the potentially overlapping distal cap surfaces. For each point one or more ray intersections were found and a simple average was obtained. This produced the averaged distal end points shown as black dots in Fig.~\ref{fig:MergedSurface}b. These points now represent an average of the measured data for the distal end. 

The third step was to form a continuous surface from these averaged points. A new 2D Delaunay triangulation was created using Comodo's \texttt{regiontrimesh} function, which uses the \texttt{DelaunayTriangulation.jl} \cite{vandenheuvel_delaunaytriangulationjl_2024}. Seeds were used to produce an approximately equilateral triangle set. The $Z$-coordinates of these newly formed triangles were obtained through interpolation of the $Z$-coordinates observed for the averaged distal end points. Although several scattered data interpolation methods can be used, natural neighbour interpolation was selected here using the NaturalNeighbours.jl Julia package \cite{vandenheuvel_naturalneighboursjl_2024} and its Sibson-$C^1$ method. This provided a high fidelity interpolation of the averaged distal end points and a smooth transition across the resolved gap. Fig.~\ref{fig:MergedSurface}c shows the obtained surface in orange. 

Once the distal end cap was obtained, the main body mesh was constructed. The first step was again to generate continuous curves using slicing and the alpha shape based method described previously. In this case, a series of offset slice curves were created, with Fig.~\ref{fig:MergedSurface}d showing spacing of 3 mm up to a height of 180 mm above the lowest point. Each curve was then sampled to produce the same number of points as the slice curve obtained for the distal end cap. In addition, the first point for each curve was selected to best conform with the first point of its lower neighbour through a simple circular shift. As each of these curves had the same number of points, and were approximately aligned in terms of their start points, they could be easily converted to a quadrilateral or triangulated surface mesh using Comodo's \texttt{grid2surf} function. An example of such a mesh is shown in green in Fig.~\ref{fig:MergedSurface}e. 

The mesh can be merged with the distal cap by sharing coincident nodes. However, as the end cap was generated through ray tracing and interpolation in the $Z$-direction, the resulting triangles may be elongated in this direction. Furthermore, the main body mesh derived directly from the slice curves may contain some triangle irregularities due to variations in curve length, which can result in over- or under-run issues of the connected corresponding curve points. To produce a final high quality triangulation, the surface was therefore remeshed using Geogram \cite{levy_variational_2013}, as implemented in the Julia package Geogram.jl \cite{moerman_geogramjl_2026}. Geogram produces a high quality, homogeneous, and near-equilateral triangulation with a desired point spacing; the example in Fig.~\ref{fig:MergedSurface}f uses a point spacing of 3 mm. 
Although this remeshing improves triangle quality, the resampling process introduces a smoothing effect that is undesirable here. Following resampling, local surface normal direction based ray tracing was used to push the vertices back to the raw DIC surfaces. Where no intersection was found, such as at the distal gap, the original coordinates were retained. Where multiple intersections were found, owing to the various overlaps in the surface sets, an average of the intersections was used. This produced a high quality triangulation, such as in Fig.~\ref{fig:MergedSurface}f, while retaining high fidelity with the DIC data and exploiting overlapping reconstructions for increased precision of the final surface. 

\subsection{DIC performance evaluation}

\subsubsection{Cylinder displacement evaluation}
A printed cylindrical object was translated using a micrometre stage in ten increments of 0.2 mm. Simultaneous images were captured, and displacement errors were computed by comparing readings measured by the platform with those computed by the MultiDIC software. The overall accuracy of the strain measurement was assessed by analysing the 3D strains, which should theoretically be zero. 

Given a known ground-truth displacement magnitude $M^{(\alpha)}_{true}$, the displacement magnitude error set is defined as: 
\begin{equation} 
    \mathbf{E_M}^{(\alpha, \ \beta,\ \gamma)} = \mathbf{M}^{(\alpha, \ \beta,\ \gamma)} - M^{(\alpha, \ \beta,\ \gamma)}_{true}
\end{equation}
with the error for the point $i$ given by
\begin{equation} 
    {E^{(\alpha, \ \beta,\ \gamma)}_M}_i = M^{(\alpha, \ \beta,\ \gamma)}_i-M^{(\alpha, \ \beta,\ \gamma)}_{true}
\end{equation}

To summarise the error distributions, the mean and standard deviations are reported for each metric: $\mu_{M}^{(\alpha)}$, $\sigma_{M}^{(\alpha)}$. No filtering or smoothing was applied to the raw data at any stage in the analysis.

\subsubsection{Shape assessment evaluation}
\begin{figure}
    \centering
    \includegraphics[width=\columnwidth, height=0.85\textheight,keepaspectratio]{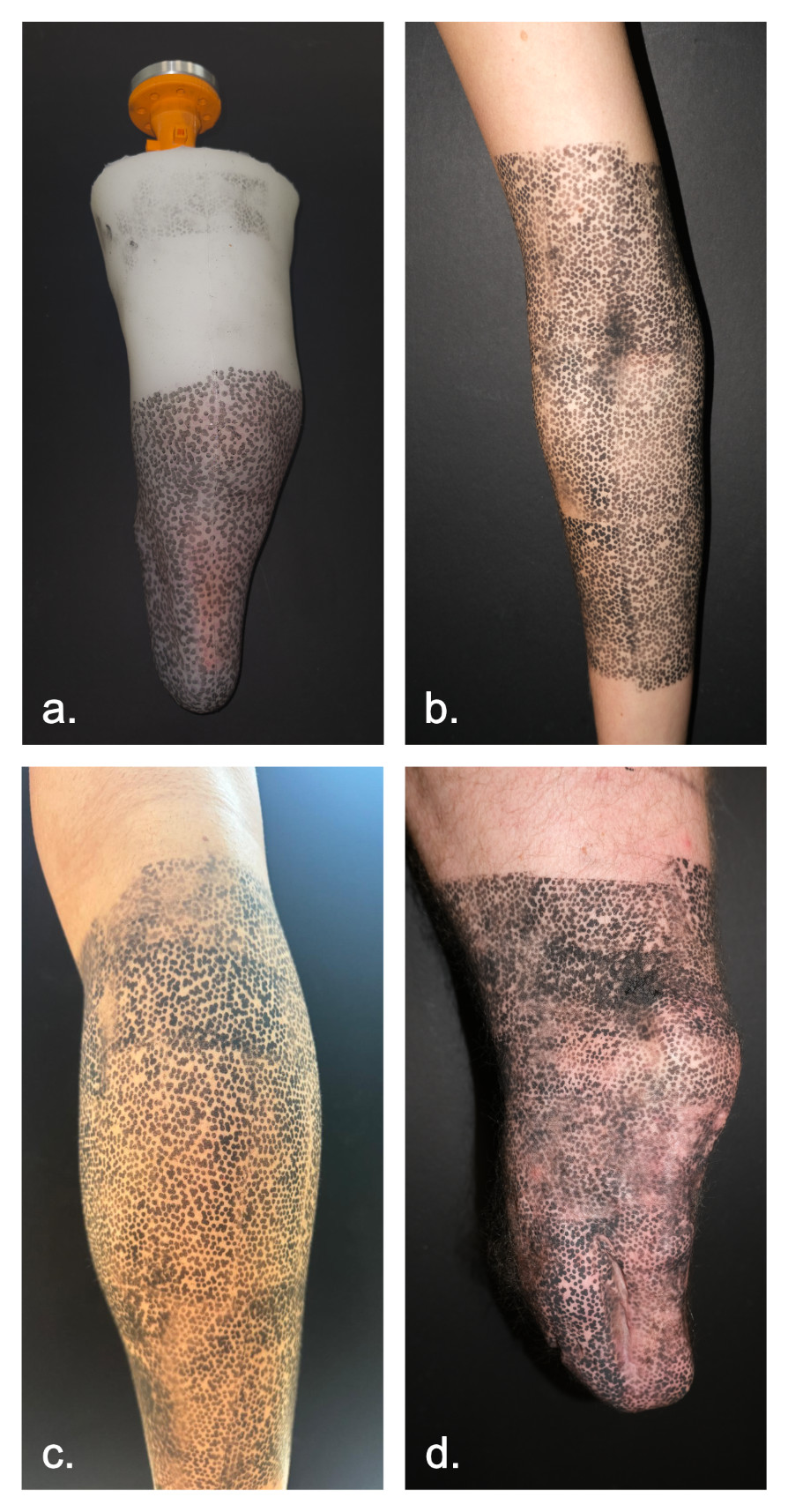}    
    \caption{(a) Anterior view of the speckled silicone transtibial residual limb phantom. (b) Anterior view of speckled forearm. (c) Posterior view of speckled lower leg. (d) Lateral view of speckled residual limb.}
    \label{fig:SpeckledLimbs}
\end{figure}

To evaluate how accurately the framework reproduced 3D geometry, a speckled residual limb phantom of known shape (Fig.~\ref{fig:SpeckledLimbs}, a) was imaged in a static, unloaded configuration and reconstructed with the MultiDIC workflow. The reconstruction was compared with the reference geometry taken from the original STL model. The two surfaces were rigidly aligned by iterative closest point (ICP) registration \cite{besl_method_1992}, and surface-to-surface distances were obtained via ray tracing from each STL model reference point along its outward normal and measuring the distance to intersections with the DIC surfaces. Where DIC surfaces overlapped, ray tracing yielded several intersections and the mean intersection was used. Positive distances denote the DIC surface being too large or outside of the phantom surface while negative distances denote the DIC surface being too small or inside the phantom surface. Finally, the following summary statistics were computed: the mean and standard deviation of the signed distance, the mean absolute distance, and the maximum absolute distance. 

\subsection{In vivo demonstrations}
Stochastic patterns were generated with Fleckit \cite{moerman_fleckitjl_2025} at a mean feature size of 2 mm ($\approx 55\%$ coverage) \cite{reu_all_2014, reu_speckle_density_2015} and applied to the skin by means of an airbrush and vinyl stencil transfer, giving an approximate speckle size of 20 pixels at the working image scale. 
Informed consent was obtained for each in vivo case and the research protocols were approved by the Research Ethics Committee of the University of Galway (Approval 2024.01.018).

\subsubsection{Forearm joint rotation} \label{ForearmJointRotation}
Forearm rotation was analysed to assess the capability of the system to resolve kinematically driven surface deformation in a highly curved anatomical region under realistic conditions. A single participant performed a controlled forearm rotation (pronation to supination). During forearm rotation the subject was instructed to maintain a stationary elbow joint. This motion induces spatially heterogeneous deformation and can be thought of as a twist with near-zero motion at the elbow joint and the largest rotation towards the wrist. Speckles were applied to the forearm between the wrist joint and elbow. Six positions were held spanning supination to pronation while the system captured a synchronised image set. The region of interest was defined between the wrist and elbow, where curvature and out-of-plane motion are pronounced. 

\subsubsection{Plantar flexion} \label{PlantarFlexion}
Plantar flexion was investigated to evaluate the system's ability to capture muscle driven surface deformation. A single participant performed controlled plantar flexion while seated, leading to activation of the triceps surae muscle group (gastrocnemius and soleus). This motion produces complex, non-uniform deformation of the surface with localised bulging and transverse expansion of the posterior lower leg \cite{kelp_effects_2024}. Speckles were applied to the calf region and the 360\degree{} camera system simultaneously captured image sets throughout the movement cycle. The region of interest was defined on the lower leg between the ankle and knee joints and 3D reconstructions were obtained with the MultiDIC workflow described in Section~\ref{DigitalImageCorrelationMethods}.

\subsubsection{Residual limb geometry} \label{ResidualLimb}
Residual limb surface mapping was performed to evaluate the capability of the system to capture subject specific three-dimensional geometry in a clinically relevant context \cite{dickinson_registering_2016}. Speckles were applied to a transtibial residual limb which was imaged using the full 20-camera configuration, including the four lower cameras (2 StereoPi systems) located on a lower row and angled upwards to enable accurate distal end imaging and to prevention occlusions. The residual limb presents a challenging measurement scenario due to its complex, non-axisymmetric geometry and the presence of undercuts. Synchronous images were acquired in a static, unloaded configuration to capture baseline geometry. The region of interest consisted of the residual limb up to the knee joint. As no external loading or motion was applied, the analysis focused solely on geometric reconstruction. 

\subsubsection{DIC parameters}
Subsets were circular, centred on integer pixel positions in the reference configuration, with a first-order shape function mapping each subset to the current configuration. Subset radius and step size were selected per experiment according to the size of the region of interest and the expected displacement magnitude; values for all experiments are given in Table~\ref{tab:dicparams}.

\begin{table*}[t]
\centering
\caption{DIC analysis parameters for each experiment}
\label{tab:dicparams}
\begin{tabular}{lccccc}
\hline
 & Cylinder & Phantom & Forearm & Plantar & Residual \\
 & translation & shape & rotation & flexion & limb \\
\hline
Subset radius [px]            & 20 & 40 & 40 & 40 & 40 \\
Step size [px]                & 10 & 10 & 10 & 10 & 10 \\
Cameras                       & 16 & 20 & 16 & 16 & 20 \\
Stereo-pairs reconstructed    & 16 & 18 & 16 & 16 & 18 \\
Number of states              & 11 & 1 &  6 &  9 &  1 \\
Trigger mode                  & UDP & GPIO & GPIO & GPIO & GPIO\\
\hline
\end{tabular}
\end{table*}

\section{Results}
\subsection{DIC performance evaluation}
\subsubsection{Cylinder displacement evaluation}

\begin{figure}
    \centering
    \includegraphics[width=\columnwidth, height=\textheight,keepaspectratio]{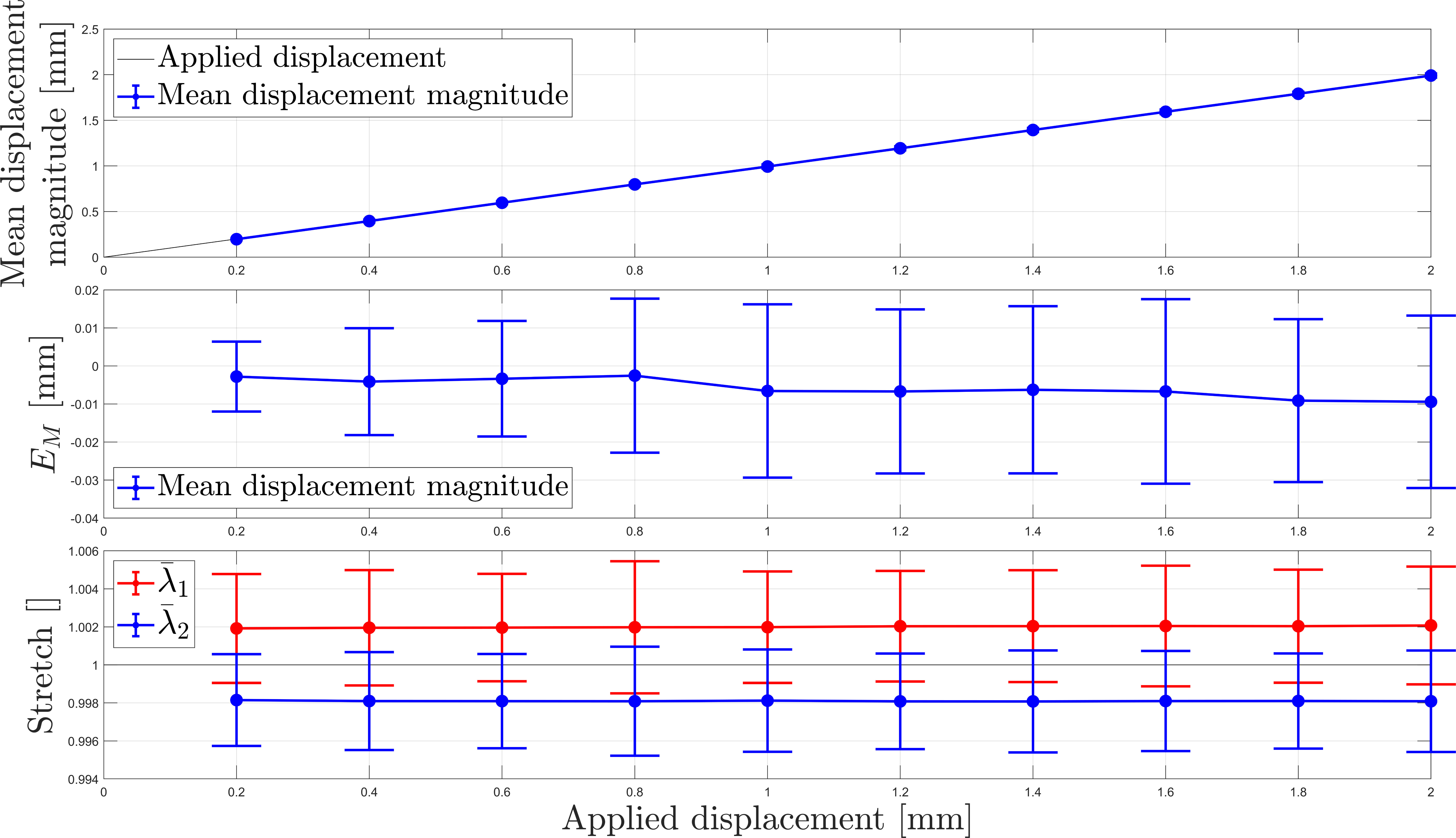}    
    \caption{System performance under imposed rigid body translation of a speckled cylinder. A micrometre stage applied ten successive translations of 0.2 mm (eleven states, 0–2 mm total), imaged by 16 cameras in 16 reconstructed stereo-pairs (Table \ref{tab:dicparams}). Top: mean measured displacement magnitude against applied stage displacement. Middle: mean displacement magnitude error, the difference between measured and applied magnitude. Bottom: mean first and second principal stretches $\lambda_1$ (red) and $\lambda_2$ (blue).}
    \label{fig:ResultsRBM}
\end{figure}

Validation under rigid body translation demonstrated high accuracy and repeatability. Displacement tracking exhibited micrometre-scale precision, with the measured displacements and corresponding errors shown in Fig.~\ref{fig:ResultsRBM} (top and middle). Across all imposed translation increments, the displacement error was $0.0058 \pm 0.0193$~mm (mean $\pm$ SD), with a root mean square error (RMSE) of $0.020$ mm. Under rigid body translation the measured principal stretches remained close to unity and constant across cameras and translation steps, with $\lambda_1 = 1.002\pm 0.003$ and $\lambda_2 = 0.998\pm 0.002$ (mean $\pm$ SD). The small and approximately symmetric offsets of $\lambda_1$ above and $\lambda_2$ below unity correspond to an effective strain noise floor of approximately $2 \times 10^{-3}$ in principal stretch (Fig.~\ref{fig:ResultsRBM}, bottom), attributed to residual calibration and triangulation error rather than to genuine deformation \cite{shao_experimental_2018}. This value provides the reference against which the in vivo stretch magnitudes reported in Section~\ref{PlantarFlexionResults} should be interpreted. Collectively, these results indicate that the system resolves translations with sub-pixel accuracy while avoiding artificial strain artefacts during rigid body motion. 

\subsubsection{Shape assessment evaluation}
\begin{figure}
    \centering
    \includegraphics[width=\columnwidth]{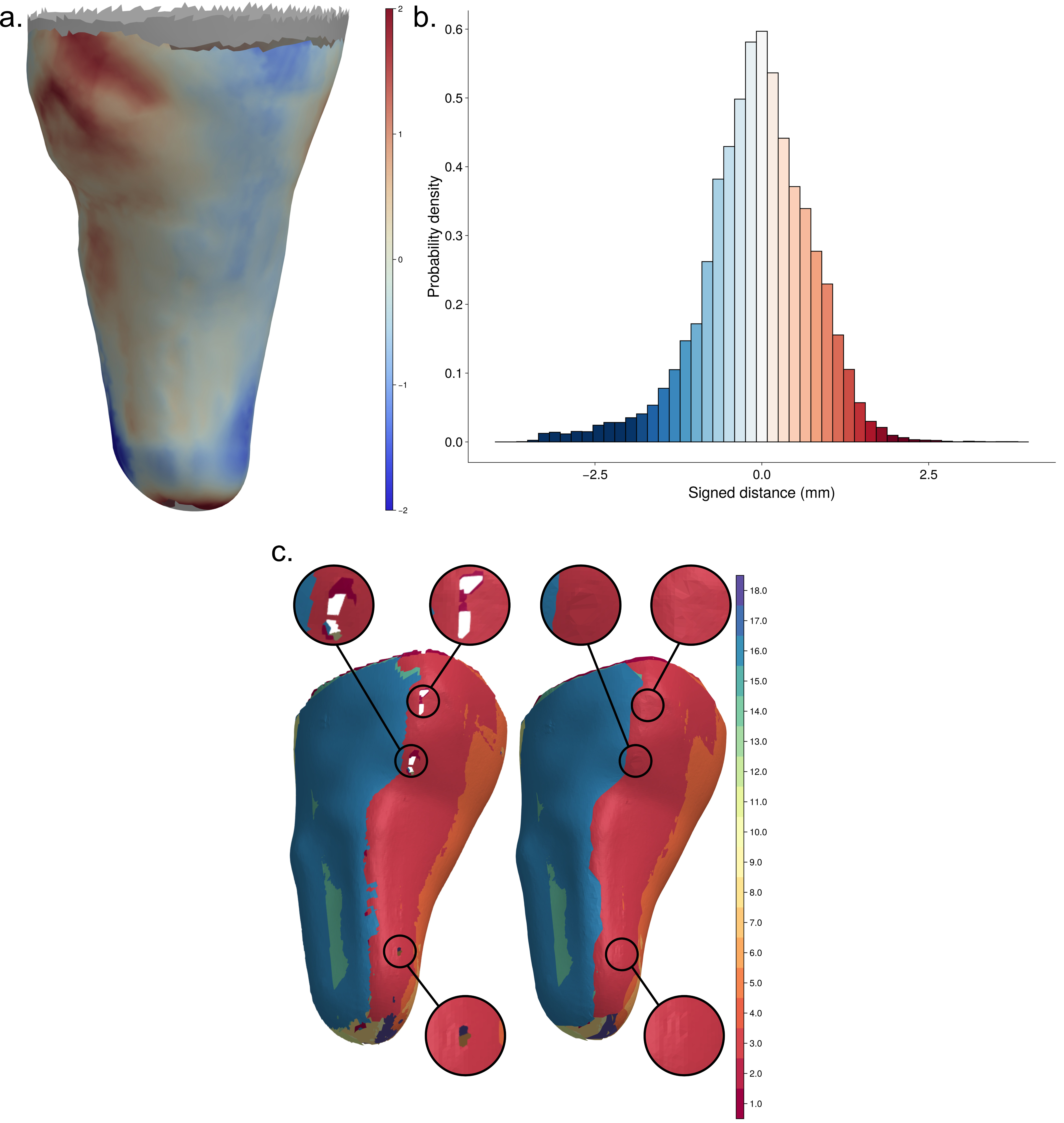}
    \caption{Shape assessment of the residual limb phantom reconstruction. (a) Surface-to-surface deviation between the reconstructed phantom and the reference geometry, taken as the STL model used to 3D print the mould from which the silicone phantom was cast. Positive values (red) indicate that the reconstructed surface lies outside the reference surface, negative values (blue) that it lies inside. The largest deviations are confined to the distal end, where camera occlusion occurred, rather than being distributed across the surface. (b) Distribution of the signed surface-to-surface distances, coloured according to the deviation scale in (a); the distribution is centred close to zero. (c) Alpha shape closure of holes left by regions of poor correlation on the same reconstruction, before (left) and after (right) closure. Colours denote the index of the stereo-pair contributing each face (1--18); filled regions are geometric estimates constrained by the surrounding measured vertices and carry no correlation information.}
    \label{fig:PhantomShape}
\end{figure}

The surface reconstructed from the DIC limb phantom showed close agreement with the reference geometry defined by the phantom STL model. Across the imaged region the mean signed distance between the two surfaces was $-0.082$ mm, which is indicative of the accuracy of the shape assessment. The standard deviation of the signed distances was 0.819 mm which reflects precision of the shape assessment. The mean absolute distance was 0.618 mm, demonstrating that, on average, the reconstructed geometry deviated from the reference by approximately half a millimetre. The maximum absolute deviation was 3.764 mm. However, these larger discrepancies were confined to localised regions at the distal end of the phantom where camera occlusions occurred rather than distributed across the surface. The spatial distribution of the distance between the DIC and phantom surface is shown in Fig.~\ref{fig:PhantomShape}a, where red regions denote areas where the reconstruction overestimated the reference surface and blue regions denote underestimation, with values near zero indicating close correspondence. Overall, these results indicate that the DIC-derived reconstruction reproduced the reference limb geometry with sub-millimetre mean accuracy. Fig.~\ref{fig:PhantomShape}c shows the surface before and after alpha-shape closure of regions of poor correlation.

\subsection{In vivo demonstrations}

\subsubsection{Forearm joint rotation} \label{ForearmJointRotationResults} 

\begin{figure}
    \centering
    \includegraphics[width=\columnwidth]{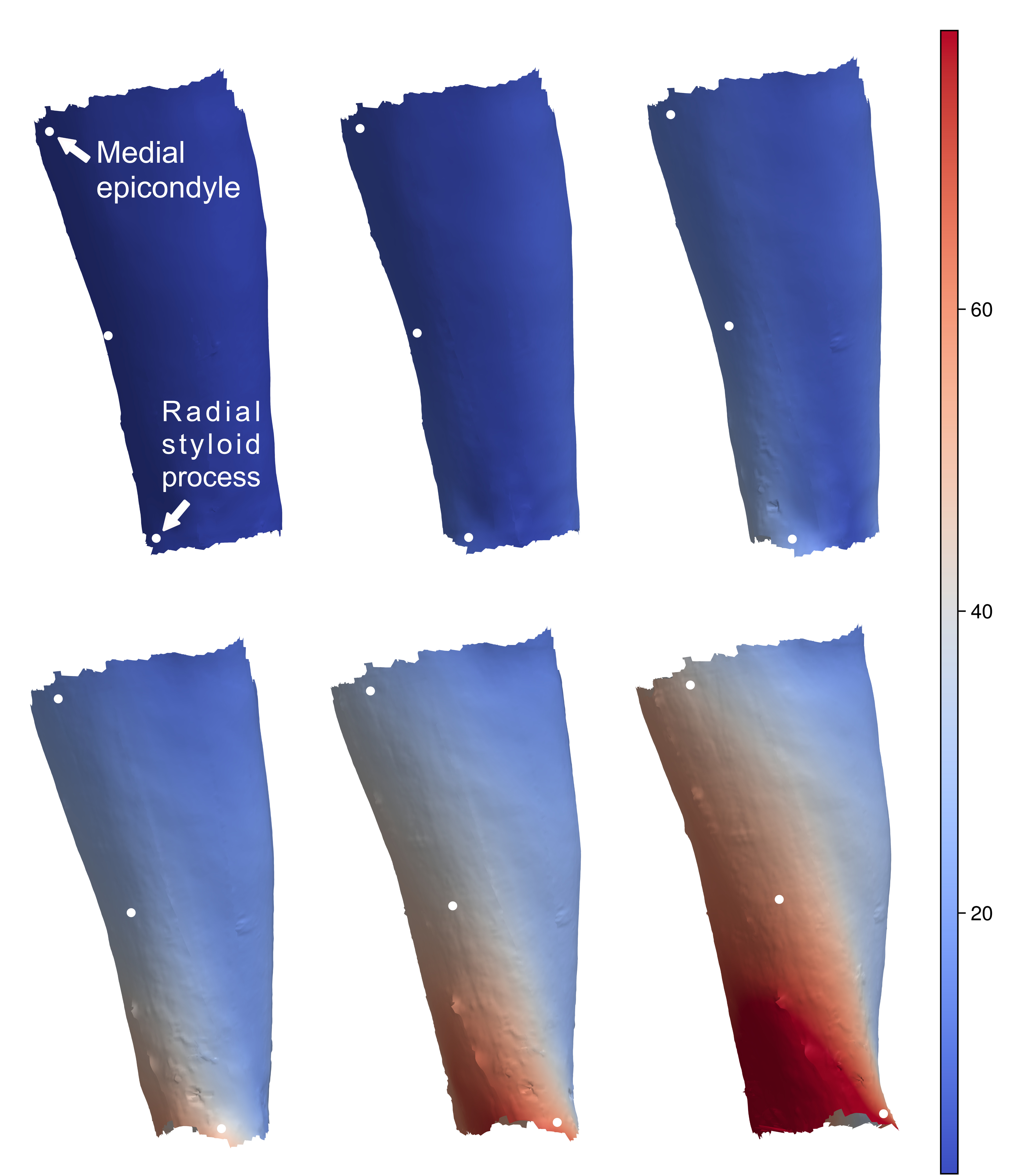}    
    \caption{Full-field displacement magnitude (mm) over the forearm during rotation from pronation to supination, shown for six successive states (left to right, top to bottom). Three surface markers are shown as white spheres: a proximal marker over the medial epicondyle of the humerus, a distal marker over the radial styloid process, and an intermediate marker at approximately mid-forearm between the two. Displacements are computed relative to the initial pronated configuration and reach approximately $60$ mm at the distal wrist while the proximal antecubital region remains below $5$ mm.}
    \label{fig:ForearmRotation}
\end{figure}
Displacements were computed relative to the initial neutral pronated position. The full-field distribution over the forearm is shown in Fig.~\ref{fig:ForearmRotation}. Displacement magnitude varies systematically along the limb. The proximal antecubital fossa region remains almost stationary with magnitudes below 5 mm, while the distal wrist region reaches approximately 60 mm as the radius rotates about the ulna. Between the two regions the field varies smoothly, with values of about 40 mm across the mid forearm. Magnitudes grow through the motion cycle and are largest at the later stages of rotation. This is a controlled joint driven test of the framework under large limb twist, out-of-plane displacement and complex surface curvature. 

\subsubsection{Plantar flexion} \label{PlantarFlexionResults}
\begin{figure}
    \centering
    \includegraphics[width=\columnwidth]{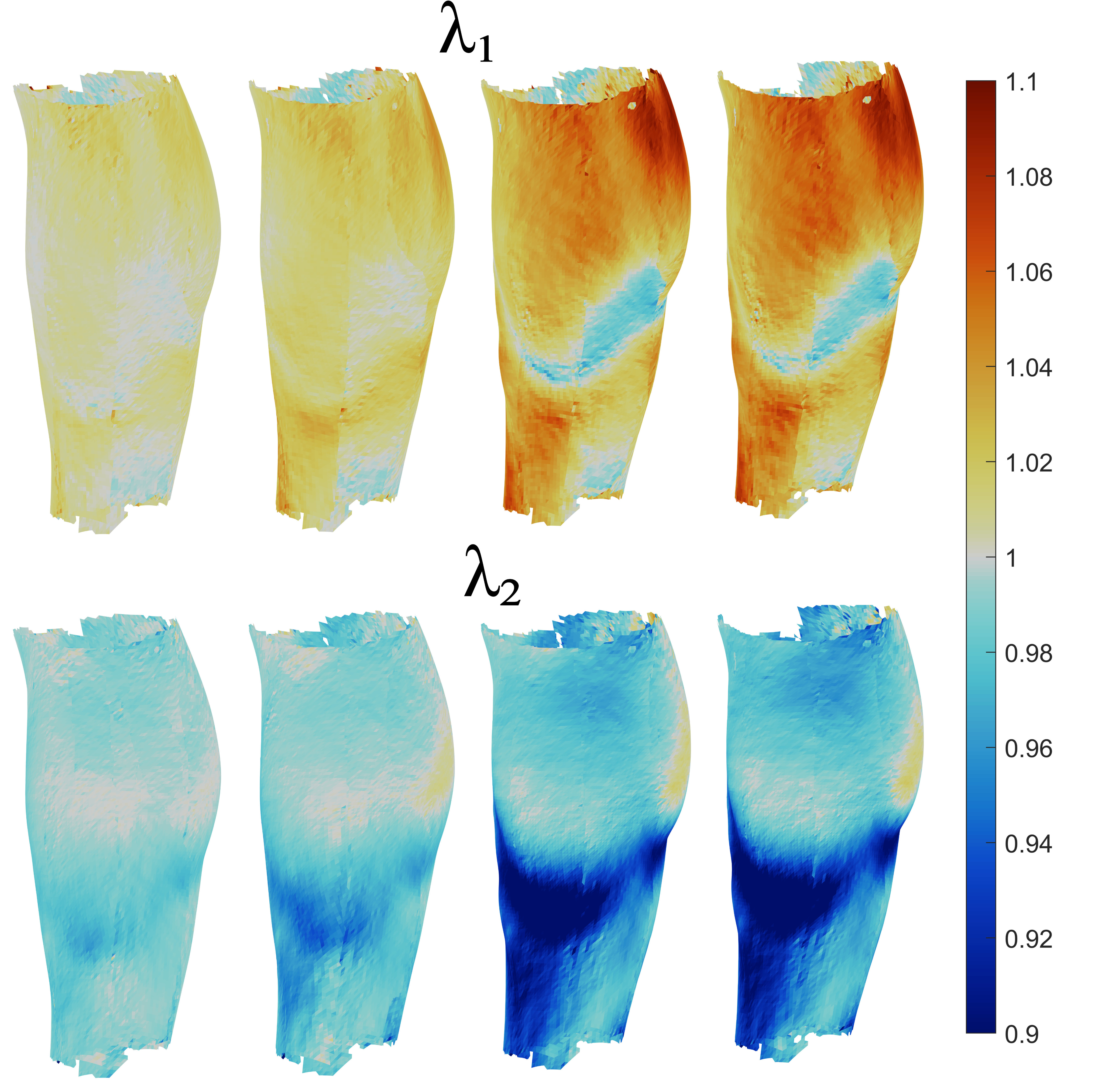}  
    \caption{Full-field principal stretch distributions over the posterior lower leg during plantar flexion, computed relative to the neutral reference configuration. Top row: first principal stretch $\lambda_1$, reaching peak values of approximately $1.10$ over the muscle belly, consistent with longitudinal elongation of skin over the contracting gastrocnemius. Bottom row: second principal stretch $\lambda_2$, showing compressive deformation concentrated distally and medially as the muscle belly expands transversely. Posterior view; proximal at top, distal at bottom.}
    \label{fig:CalfPrincipalStretches}
\end{figure}

Displacement and stretches were computed relative to the initial neutral position, allowing quantification of spatially heterogeneous deformation associated with muscle contraction. The first and second principal stretch fields ($\lambda_1$ and $\lambda_2$) across the posterior lower leg surface are presented in Fig.~\ref{fig:CalfPrincipalStretches}. As plantar flexion progressed, the first principal stretch $\lambda_1$ revealed localised regions of elevated tensile stretch concentrated over the central and proximal calf surface, consistent with longitudinal elongation of skin over the contracting gastrocnemius. $\lambda_1$ values ranged from approximately 1.00 in the reference configuration to peak values of 1.10 at maximal plantar flexion, with the highest stretches localised over the muscle belly. The second principal stretch $\lambda_2$ displayed complementary patterns, with regions of compressive deformation predominantly in the distal and medial areas of the calf as the muscle belly bulged outward. Both stretch components evolved progressively across the motion, with peak magnitudes at the mid to late stages of plantar flexion. These full-field, 360\degree{} reconstructions capture the spatial heterogeneity of surface deformation that would be difficult to resolve with 2D or single stereo camera measurement approaches.  
 
\subsubsection{Residual limb}
\begin{figure}
    \centering
    \includegraphics[width=0.9\columnwidth]{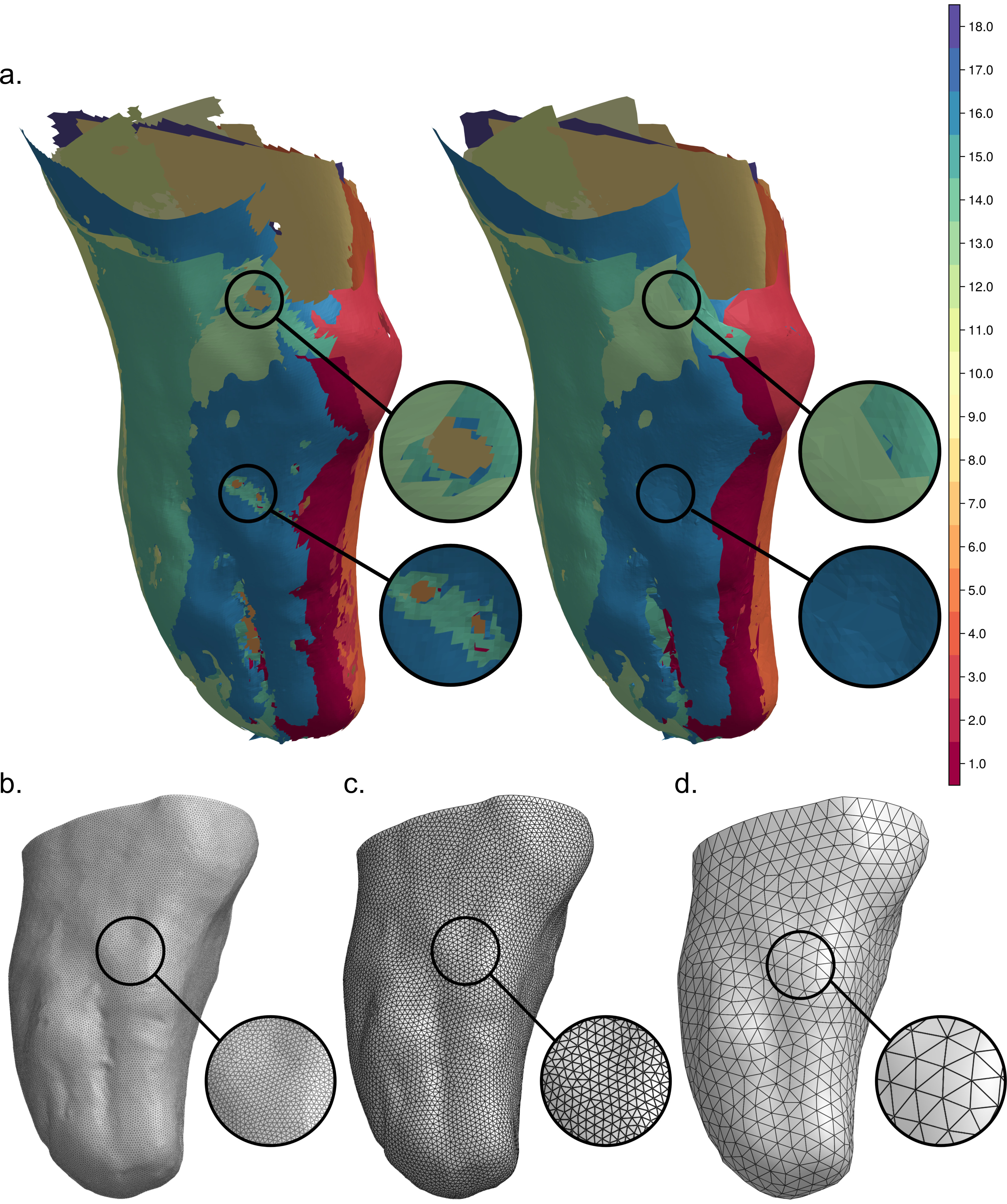}    
    \caption{Surface closure and remeshing of the in vivo transtibial residual limb reconstruction. (a) Alpha shape closure of holes left where correlation failed or where no camera pair viewed the surface, principally at the distal end; left, merged DIC surface before closure, right, the same surface after closure. Colours denote the index of the stereo-pair contributing each face (1--18), from twenty cameras and eighteen reconstructed stereo-pairs (Table~\ref{tab:dicparams}); filled regions are geometric estimates and carry no correlation information. (b)--(d) Geogram remeshing of the merged surface at (b) 1.5 mm, (c) 3 mm and (d) 6 mm point spacing, each followed by normal-direction ray tracing back onto the raw DIC surfaces (Section~\ref{SingleMergedSurfaceReconstruction}). Insets show local element size at matched positions. Surface shape is preserved across all three densities, so element size can be selected to suit the intended application, from coarse meshes for shape comparison and socket design to fine meshes for finite element analysis.}
    \label{fig:ResidualLimbMesh}
\end{figure}

The reconstructed surface geometry provides a detailed representation of the residual limb shape, including local curvature, anatomical contours, and regions that are difficult to capture using conventional scanning approaches. As shown in Fig.~\ref{fig:ResidualLimbMesh}b--d, high-quality triangulation was produced across multiple point spacings (1.5 mm, 3 mm, and 6 mm) using Geogram remeshing followed by back ray tracing. This process preserved surface shape and fine details across all target element densities without sacrificing geometric fidelity. This sensitivity to fine surface details is visually highlighted by the principal curvature analysis (Fig.~\ref{fig:Curvature}, Appendix~\ref{secA2}), where complex geometric features such as local scarring and underlying bony ridges are clearly resolved on the reconstructed mesh. This demonstration therefore highlights the system's ability to perform high resolution, full-field shape capture in anatomically complex and clinically relevant geometries, complementing the deformation focused analyses presented in Sections~\ref{ForearmJointRotationResults} and \ref{PlantarFlexionResults}.

\section{Discussion}
This work describes an open source multi-camera 3D DIC framework and a twenty camera, 360\degree{} implementation of it, built from Raspberry Pi High Quality camera modules and StereoPi boards, evaluated against rigid body translation and a residual limb phantom of known geometry, and applied to a forearm rotation, plantar flexion and residual limb shape capture. DIC is well established in experimental biomechanics \cite{schreier_image_2009, palanca_use_2016}, but its application on whole limb segments is limited by narrow fields of view and by the out-of-plane motion that human movement generally involves. 

Under the imposed rigid body translation the mean displacement error was $0.0058 \pm 0.0193$ mm against increments of 0.2 mm. Any recorded strain was considered a measurement error as rigid body motion produces no deformation \cite{haddadi_use_2008,jones_good_2025}. Principal stretches remained at $\lambda_1 = 1.002 \pm 0.003$ and $\lambda_2 = 0.998 \pm 0.002$. These measurements are comparable to those published for the MultiDIC toolbox, which reported rigid body motion strains in the range of $10^{-3}$ and displacement errors in the order of $0.01$ mm for a 12 camera Raspberry Pi setup at similar spatial resolution \cite{MultiDIC}. They are coarser than 2 camera stereo systems that use machine vision hardware such as DuoDIC (translation error $1.3 \times 10^{-3}$~mm, strain error $3.4 \times 10^{-4}$) \cite{solav_duodic_2022}, which reflects the trade-off accepted in covering a 360\degree{} surface with low cost sensors across multiple merged stereo-pairs on raw unfiltered data. 

The residual limb phantom comparison yielded a mean signed distance of $-0.082 \pm 0.819$ mm (mean $\pm$ SD), a mean absolute distance of $0.618$ mm, and a maximum deviation of $3.764$ mm, indicating no consistent tendency towards systematic inflation or shrinkage. The mean absolute deviation is within the sub-millimetre range reported for three-dimensional residual limb scanning \cite{walters_smartphone_2024}. This performance also compares favourably with established residual limb scanning systems: Seminati et al. reported three-dimensional root-mean-square errors of $0.23$--$0.65$ mm for an Artec Eva structured-light scanner relative to a high-precision reference system \cite{Seminati2017ArtecEva}, while lower-cost handheld and smartphone-based alternatives have demonstrated shape errors in the millimetre range \cite{Dickinson2022Scanning}. These comparisons indicate that the proposed system achieves geometric reconstruction performance comparable to established structured-light scanning approaches and potentially superior to lower-cost alternatives. Beyond geometric reconstruction, the proposed framework can also be used to obtain full-field deformation measurements, providing spatially resolved displacement and strain information across the residual limb surface. It must be noted that the comparison was made to the STL file that was used to 3D print the mould for the silicone pouring. Although the phantom is expected to be close in shape to the 3D printed mould, and therefore the source STL file, any discrepancies in 3D printing and moulding would contribute to the error relative to the STL file. As such, the true shape-assessment accuracy may be better than these values suggest. The largest errors were confined to the distal end occlusions rather than distributed across the surface. This strengthens the argument for the inclusion of more upward facing cameras for full residual limb reconstruction. While the measurements reflect the external soft tissue surface and do not directly resolve internal tissue or bone structure, they are directly relevant to prosthetic socket design, where accurate geometric representation of the residual limb is critical for fit, comfort and load distribution \cite{sunderland_openlimbtt_2025}.

Scaling from 2 cameras to 20 made acquisition timing, rather than correlation, the limiting practical problem. Low cost single board camera arrays have been used for photogrammetric reconstruction with acceptable results \cite{kersten_development_2024}, but timing synchronisation does not necessarily scale with camera count. The UDP trigger requires no additional wiring and is convenient for quasi-static or iterative work, however, broadcast timing over a local network is non-deterministic, and differences in capture times may manifest as spurious motion between views that the reconstruction cannot separate from real motion. Driving the trigger over GPIO removes the network transmission from the synchronisation pathway, leaving the timing primarily dependent on GPIO interrupt handling and the response of \texttt{raspistill} to \texttt{SIGUSR1}.  

MultiDIC tracks each stereo-pair independently from a fixed reference and merges reconstructions spatially within each frame. During the forearm rotation, speckled material in the region of interest left the field of view of one pair and entered another, so displacement could not be followed continuously within any single pair and the affected vertices returned NaN. The ray tracing and barycentric interpolation step introduced here recovers total displacement by transferring fields between overlapping meshes, using the ray to triangle intersection formulation of M\"{o}ller and Trumbore \cite{moller_fast_1997}, and it extends the usable rotation range past what one camera pair can follow. To the authors' knowledge, this is the first demonstration of continuous displacement tracking across multiple overlapping stereo camera pairs.  However, while the approach can accommodate motions substantially larger than the field of view of a single stereo-pair, tracking over many successive steps may require smoothing or noise-suppression methods to limit the accumulation of measurement error.

This capability was demonstrated during pronation to supination rotation of the forearm, where speckled material moved between adjacent camera pair fields of view and no single pair could follow the same material continuously throughout the movement. Displacement magnitudes across the forearm are reported in Fig.~\ref{fig:ForearmRotation}. Previous full-field work on this region has been confined to a single view, covering an area small enough for one stereo-pair. Maiti et al. applied 3D DIC to the volar forearm during elbow flexion and extension \cite{maiti_vivo_2016}, and Obropta and Newman measured elbow principal strains during flexion \cite{obropta_comparison_2015}. Here, circumferential coverage is added through rotations large enough to move material between camera pairs, which single view arrangements cannot follow. 

The alpha shape hole filling \cite{edelsbrunner_three-dimensional_1994} presented here closes the boundary erosions and holes resulting from incomplete surface reconstruction, producing continuous surfaces suitable for meshing and comparison (Figs. \ref{fig:PhantomShape}c and \ref{fig:ResidualLimbMesh}a). 

Full-field strain measurements were captured over the calf during plantar flexion as skeletal muscle changes shape when it contracts \cite{dick_geometric_2018}. The first principal stretch was elevated over the central and proximal calf, which is consistent with longitudinal extension of skin over the contracting gastrocnemius, while the second principal stretch showed compression concentrated distally and medially as the muscle belly expanded outwards.

The system and study have several limitations. Each in vivo case used one participant and one trial, so between subject and between session repeatability is untested. DIC derives full-field geometry and deformation at the external soft tissue surface, but produces no information about underlying muscle or bone. 
The processing pipeline is dispersed across several environments. Calibration and reconstruction are carried out in MATLAB using MultiDIC, Ncorr and the Computer Vision Toolbox, while surface closure, displacement transfer and remeshing are performed in Julia. The code created here is publicly available, however, the framework is not entirely open source as the correlation and calibration stages require a commercial runtime and toolbox license. Consolidating the workflow into one coherent open source framework is a priority for future development. 
While rolling shutter sensors were adequate for quasi-static imaging, a global shutter sensor is recommended for applications involving rapid movements to avoid spurious strain values resulting from the ''jello effect''. A GPIO trigger was used to address synchronisation, eliminating network transmission from the timing chain. However, the response of \texttt{raspistill} to \texttt{SIGUSR1} and the residual inter-camera timing offset caused by GPIO interrupt handling were not separately measured and therefore remain unquantified. 

Going forward, the most immediate extension is to combine the framework with controlled mechanical loading. Imaging the residual limb in a static, unloaded configuration captured baseline geometry but not the deformation that occurs under socket loading, which is directly related to the fitting of transtibial prosthetic sockets. Coupling the 360\degree{} system with indentation instrumentation would enable full field deformation to be recorded simultaneously with applied load, providing experimental data for inverse finite element modelling of subject-specific soft-tissue properties. 

\section{Conclusion}
This work presents an open source, multi-camera, 3D DIC framework assembled from Raspberry Pi High Quality camera modules and StereoPi boards, together with the acquisition, triggering, calibration and reconstruction workflow needed to operate it at an arbitrary camera count. A twenty camera, 360\degree{} implementation is described and evaluated. Two triggering routes were implemented, a UDP broadcast trigger and a GPIO hardware trigger. Reconstruction extends the MultiDIC pipeline with alpha shape surface closure and a ray tracing and barycentric transfer step that recovers displacement across stereo camera pairs when material leaves the field of view of any single pair and a procedure for merging per pair reconstructions into a single closed surface of controllable element density. 

Performance of the system was quantified under rigid body motion and shape reconstruction. Three in vivo cases demonstrated the range of the framework. These were: displacement tracking across the forearm through rotations large enough to carry material between camera-pair fields of view; full-field strain over the posterior lower leg during plantar flexion; and static geometry capture of a transtibial residual limb. The system therefore supports measurements of full-field surface geometry, to sub-millimetre mean accuracy, and of surface strain. The image acquisition, triggering scheme, reconstruction workflow and all hardware files developed are available open source on GitHub \cite{panoptes_2026}. In doing so, this framework offers a reproducible starting point for others to adopt and extend to soft tissue measurement problems beyond those shown here. 

\section*{Acknowledgements}
The authors would like to thank Evgeniy Pomazov for providing technical support and StereoPi hardware.

\section*{Declarations}

\bmhead{Funding}
This work was supported in part by the Taighde \'Eireann -- Research Ireland Centre for Software Research, LERO, under Grant 13/RC/2094\_P2. 

\bmhead{Competing interests}
The authors declare no competing interests.

\bmhead{Ethics approval and consent to participate}
This study was approved by the Research Ethics Committee, University of Galway (Approval 2024.01.018). All procedures involving human participants were in accordance with the 1964 Declaration of Helsinki and its later amendments. Written informed consent was obtained from all participants prior to participation.

\bmhead{Consent for publication}
The participants provided written informed consent for the publication of images and data appearing in this article.

\bmhead{Data availability}
The datasets generated and analysed during the current study are available in the Panoptes repository \cite{panoptes_2026}.

\bmhead{Materials and code availability}
All hardware designs (CAD files), acquisition and triggering software, and the MATLAB and Julia processing code are released open source in the Panoptes repository \cite{panoptes_2026}.

\noindent
If any of the sections are not relevant to your manuscript, please include the heading and write `Not applicable' for that section. 






\begin{appendices}

\section{Ray tracing and barycentric interpolation schematic}\label{secA1}

\begin{figure}[H]
    \centering
    \includegraphics[width=\columnwidth]{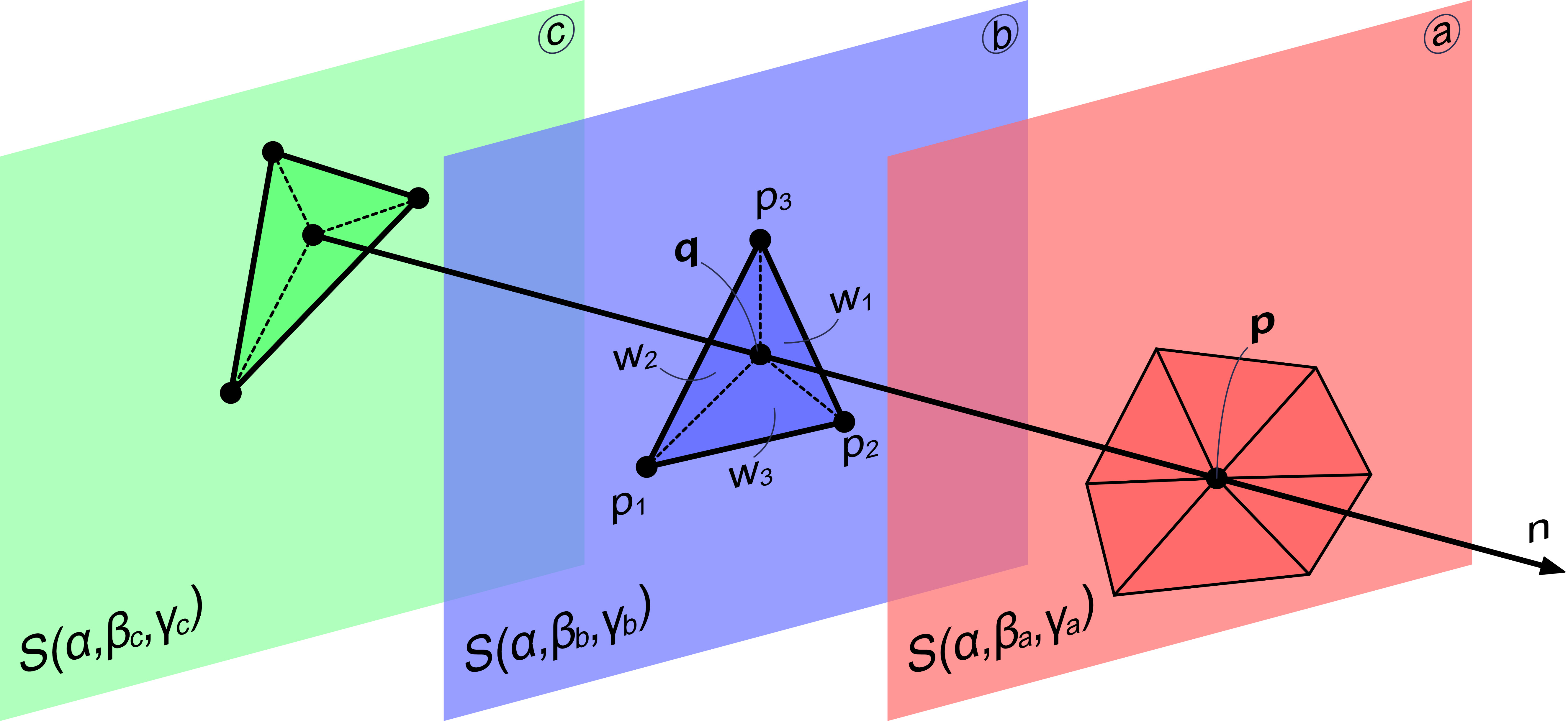}    
    \caption{Transfer of displacement between overlapping stereo-pair surfaces through ray tracing and barycentric interpolation. Meshes (a) red, (b) blue, and (c) green are triangulated reconstructions of the same surface region, obtained from stereo-pairs with spatial or temporal overlap. The offset between the surfaces is exaggerated for visualisation purposes.}
    \label{fig:BarycentricCoordinates}
\end{figure}

\section{Principal curvature analysis of the residual limb}\label{secA2}

\begin{figure}[H]
    \centering
    \includegraphics[width=\columnwidth]{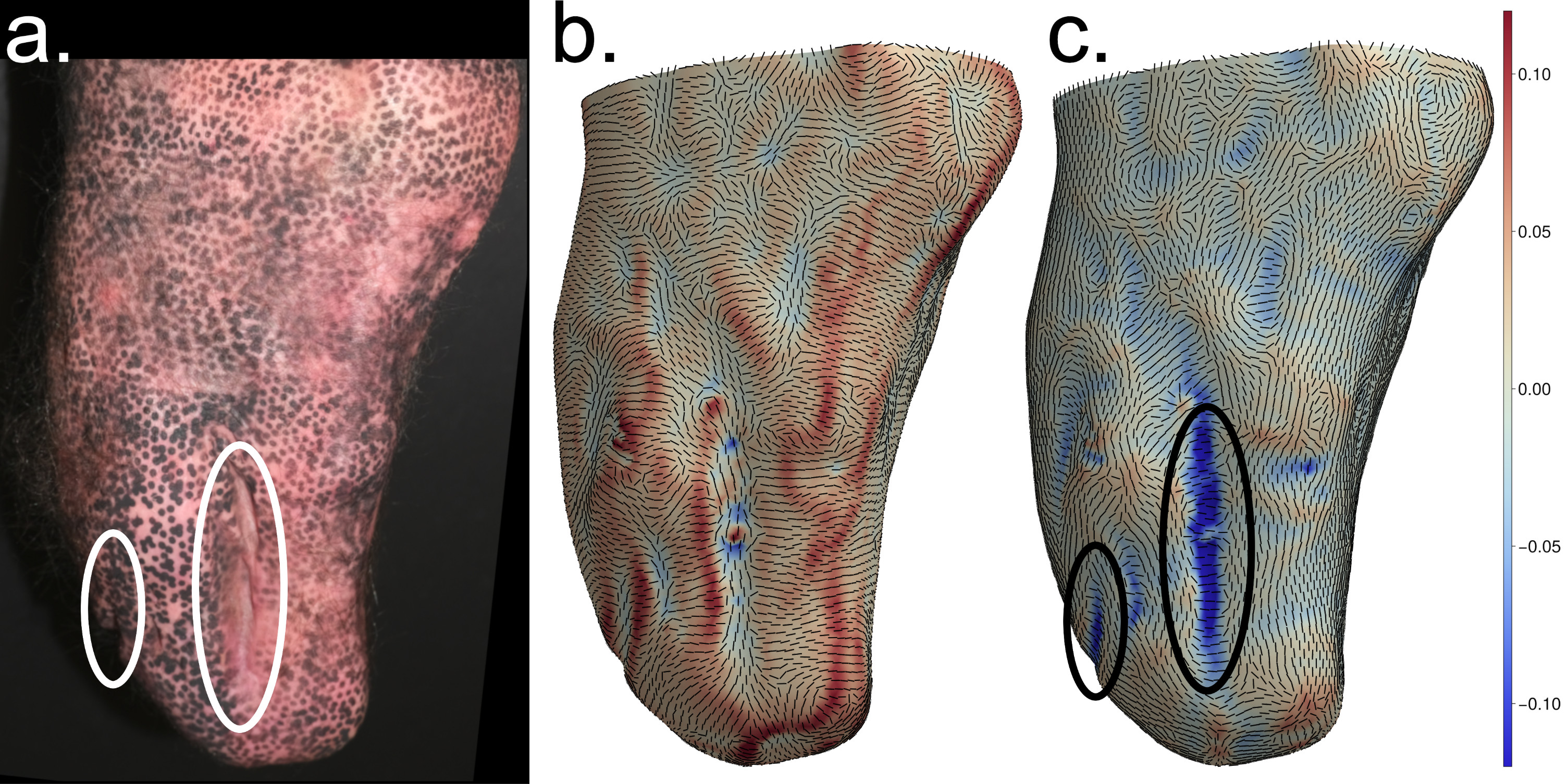}    
    \caption{Curvature analysis of the residual limb. (a) The limb surface presenting with regional scarring (encircled by ellipses); (b) first principal curvature highlighting these regions and underlying bone ridges; (c) second principal curvature.}
    \label{fig:Curvature}
\end{figure}




\end{appendices}


\bibliography{Preprint}


\begin{thebibliography}{47}
\ifx \bisbn   \undefined \def \bisbn  #1{ISBN #1}\fi
\ifx \binits  \undefined \def \binits#1{#1}\fi
\ifx \bauthor  \undefined \def \bauthor#1{#1}\fi
\ifx \batitle  \undefined \def \batitle#1{#1}\fi
\ifx \bjtitle  \undefined \def \bjtitle#1{#1}\fi
\ifx \bvolume  \undefined \def \bvolume#1{\textbf{#1}}\fi
\ifx \byear  \undefined \def \byear#1{#1}\fi
\ifx \bissue  \undefined \def \bissue#1{#1}\fi
\ifx \bfpage  \undefined \def \bfpage#1{#1}\fi
\ifx \blpage  \undefined \def \blpage #1{#1}\fi
\ifx \burl  \undefined \def \burl#1{\textsf{#1}}\fi
\ifx \doiurl  \undefined \def \doiurl#1{\url{https://doi.org/#1}}\fi
\ifx \betal  \undefined \def \betal{\textit{et al.}}\fi
\ifx \binstitute  \undefined \def \binstitute#1{#1}\fi
\ifx \binstitutionaled  \undefined \def \binstitutionaled#1{#1}\fi
\ifx \bctitle  \undefined \def \bctitle#1{#1}\fi
\ifx \beditor  \undefined \def \beditor#1{#1}\fi
\ifx \bpublisher  \undefined \def \bpublisher#1{#1}\fi
\ifx \bbtitle  \undefined \def \bbtitle#1{#1}\fi
\ifx \bedition  \undefined \def \bedition#1{#1}\fi
\ifx \bseriesno  \undefined \def \bseriesno#1{#1}\fi
\ifx \blocation  \undefined \def \blocation#1{#1}\fi
\ifx \bsertitle  \undefined \def \bsertitle#1{#1}\fi
\ifx \bsnm \undefined \def \bsnm#1{#1}\fi
\ifx \bsuffix \undefined \def \bsuffix#1{#1}\fi
\ifx \bparticle \undefined \def \bparticle#1{#1}\fi
\ifx \barticle \undefined \def \barticle#1{#1}\fi
\bibcommenthead
\ifx \bconfdate \undefined \def \bconfdate #1{#1}\fi
\ifx \botherref \undefined \def \botherref #1{#1}\fi
\ifx \url \undefined \def \url#1{\textsf{#1}}\fi
\ifx \bchapter \undefined \def \bchapter#1{#1}\fi
\ifx \bbook \undefined \def \bbook#1{#1}\fi
\ifx \bcomment \undefined \def \bcomment#1{#1}\fi
\ifx \oauthor \undefined \def \oauthor#1{#1}\fi
\ifx \citeauthoryear \undefined \def \citeauthoryear#1{#1}\fi
\ifx \endbibitem  \undefined \def \endbibitem {}\fi
\ifx \bconflocation  \undefined \def \bconflocation#1{#1}\fi
\ifx \arxivurl  \undefined \def \arxivurl#1{\textsf{#1}}\fi
\csname PreBibitemsHook\endcsname

\bibitem[\protect\citeauthoryear{Pan}{2018}]{pan_digital_2018}
\begin{barticle}
\bauthor{\bsnm{Pan}, \binits{B.}}:
\batitle{Digital image correlation for surface deformation measurement:
  {H}istorical developments, recent advances and future goals}.
\bjtitle{Measurement Science and Technology}
\bvolume{29}(\bissue{8}),
\bfpage{082001}
(\byear{2018})
\doiurl{10.1088/1361-6501/aac55b}
\end{barticle}
\endbibitem

\bibitem[\protect\citeauthoryear{Schreier et~al.}{2009}]{schreier_image_2009}
\begin{bbook}
\bauthor{\bsnm{Schreier}, \binits{H.}},
\bauthor{\bsnm{Orteu}, \binits{J.-J.}},
\bauthor{\bsnm{Sutton}, \binits{M.A.}}:
\bbtitle{Image Correlation for Shape, Motion and Deformation Measurements:
  Basic Concepts, Theory and Applications}.
\bpublisher{Springer},
\blocation{Boston, MA}
(\byear{2009}).
\doiurl{10.1007/978-0-387-78747-3}
\end{bbook}
\endbibitem

\bibitem[\protect\citeauthoryear{Palanca et~al.}{2016}]{palanca_use_2016}
\begin{barticle}
\bauthor{\bsnm{Palanca}, \binits{M.}},
\bauthor{\bsnm{Tozzi}, \binits{G.}},
\bauthor{\bsnm{Cristofolini}, \binits{L.}}:
\batitle{The use of digital image correlation in the biomechanical area: a
  review}.
\bjtitle{International Biomechanics}
\bvolume{3}(\bissue{1}),
\bfpage{1}--\blpage{21}
(\byear{2016})
\doiurl{10.1080/23335432.2015.1117395}
\end{barticle}
\endbibitem

\bibitem[\protect\citeauthoryear{Fontalirant
  et~al.}{2026}]{fontalirant_assessment_2026}
\begin{barticle}
\bauthor{\bsnm{Fontalirant}, \binits{L.}},
\bauthor{\bsnm{Plet}, \binits{G.}},
\bauthor{\bsnm{Raviol}, \binits{J.}},
\bauthor{\bsnm{Lubrecht}, \binits{T.}},
\bauthor{\bsnm{Magoariec}, \binits{H.}},
\bauthor{\bsnm{Pailler-Mattei}, \binits{C.}}:
\batitle{Assessment of a hyperelastic model for the mechanical characterisation
  of intracranial aneurysm walls}.
\bjtitle{Experimental Mechanics}
(\byear{2026})
\doiurl{10.1007/s11340-026-01365-4}
\end{barticle}
\endbibitem

\bibitem[\protect\citeauthoryear{Dubik
  et~al.}{2026}]{dubik_time-dependent_2026}
\begin{barticle}
\bauthor{\bsnm{Dubik}, \binits{J.}},
\bauthor{\bsnm{Suarez}, \binits{A.}},
\bauthor{\bsnm{Dillard}, \binits{D.}},
\bauthor{\bsnm{Moalli}, \binits{P.}},
\bauthor{\bsnm{De~Vita}, \binits{R.}}:
\batitle{Time-dependent deformation of the vagina during gestation under
  controlled pressure}.
\bjtitle{Acta Biomaterialia}
(\byear{2026})
\doiurl{10.1016/j.actbio.2026.07.025}
\end{barticle}
\endbibitem

\bibitem[\protect\citeauthoryear{Sutton et~al.}{2008}]{sutton_effect_2008}
\begin{barticle}
\bauthor{\bsnm{Sutton}, \binits{M.A.}},
\bauthor{\bsnm{Yan}, \binits{J.H.}},
\bauthor{\bsnm{Tiwari}, \binits{V.}},
\bauthor{\bsnm{Schreier}, \binits{H.W.}},
\bauthor{\bsnm{Orteu}, \binits{J.J.}}:
\batitle{The effect of out-of-plane motion on {2D} and {3D} digital image
  correlation measurements}.
\bjtitle{Optics and Lasers in Engineering}
\bvolume{46}(\bissue{10}),
\bfpage{746}--\blpage{757}
(\byear{2008})
\doiurl{10.1016/j.optlaseng.2008.05.005}
\end{barticle}
\endbibitem

\bibitem[\protect\citeauthoryear{Blaber et~al.}{2015}]{Ncorr}
\begin{barticle}
\bauthor{\bsnm{Blaber}, \binits{J.}},
\bauthor{\bsnm{Adair}, \binits{B.}},
\bauthor{\bsnm{Antoniou}, \binits{A.}}:
\batitle{{Ncorr}: Open-source {2D} digital image correlation {MATLAB}
  software}.
\bjtitle{Experimental Mechanics}
\bvolume{55}(\bissue{6}),
\bfpage{1105}--\blpage{1122}
(\byear{2015})
\doiurl{10.1007/s11340-015-0009-1}
\end{barticle}
\endbibitem

\bibitem[\protect\citeauthoryear{Zhang}{2000}]{zhang_flexible_2000}
\begin{barticle}
\bauthor{\bsnm{Zhang}, \binits{Z.}}:
\batitle{A flexible new technique for camera calibration}.
\bjtitle{IEEE Transactions on Pattern Analysis and Machine Intelligence}
\bvolume{22}(\bissue{11}),
\bfpage{1330}--\blpage{1334}
(\byear{2000})
\doiurl{10.1109/34.888718}
\end{barticle}
\endbibitem

\bibitem[\protect\citeauthoryear{Moerman}{2018}]{Gibbon}
\begin{barticle}
\bauthor{\bsnm{Moerman}, \binits{K.M.}}:
\batitle{{GIBBON}: The geometry and image-based bioengineering add-on}.
\bjtitle{The Journal of Open Source Software}
\bvolume{3}(\bissue{22}),
\bfpage{506}
(\byear{2018})
\doiurl{10.21105/joss.00506}
\end{barticle}
\endbibitem

\bibitem[\protect\citeauthoryear{Solav et~al.}{2018}]{MultiDIC}
\begin{barticle}
\bauthor{\bsnm{Solav}, \binits{D.}},
\bauthor{\bsnm{Moerman}, \binits{K.M.}},
\bauthor{\bsnm{Jaeger}, \binits{A.M.}},
\bauthor{\bsnm{Genovese}, \binits{K.}},
\bauthor{\bsnm{Herr}, \binits{H.M.}}:
\batitle{{MultiDIC}: An open-source toolbox for multi-view {3D} digital image
  correlation}.
\bjtitle{IEEE Access}
\bvolume{6},
\bfpage{30520}--\blpage{30535}
(\byear{2018})
\doiurl{10.1109/ACCESS.2018.2843725}
\end{barticle}
\endbibitem

\bibitem[\protect\citeauthoryear{Edelsbrunner and
  M{\"u}cke}{1994}]{edelsbrunner_three-dimensional_1994}
\begin{barticle}
\bauthor{\bsnm{Edelsbrunner}, \binits{H.}},
\bauthor{\bsnm{M{\"u}cke}, \binits{E.P.}}:
\batitle{Three-dimensional alpha shapes}.
\bjtitle{ACM Transactions on Graphics (TOG)}
\bvolume{13}(\bissue{1}),
\bfpage{43}--\blpage{72}
(\byear{1994})
\doiurl{10.1145/174462.156635}
\end{barticle}
\endbibitem

\bibitem[\protect\citeauthoryear{Moerman et~al.}{2025}]{moerman_comodojl_2025}
\begin{botherref}
\oauthor{\bsnm{Moerman}, \binits{K.M.}},
\oauthor{\bsnm{Satman}, \binits{M.H.}},
\oauthor{\bsnm{VandenHeuvel}, \binits{D.}},
\oauthor{\bsnm{{chethana-rao}}},
\oauthor{\bsnm{Polanco}, \binits{J.I.}},
\oauthor{\bsnm{{Simon}}}:
Comodo.jl: A {Julia} package for computational mechanics and design
(2025).
\doiurl{10.5281/zenodo.17036196} .
\url{https://zenodo.org/records/17036196}
\end{botherref}
\endbibitem

\bibitem[\protect\citeauthoryear{M{\"o}ller and
  Trumbore}{1997}]{moller_fast_1997}
\begin{barticle}
\bauthor{\bsnm{M{\"o}ller}, \binits{T.}},
\bauthor{\bsnm{Trumbore}, \binits{B.}}:
\batitle{Fast, minimum storage ray-triangle intersection}.
\bjtitle{Journal of Graphics Tools}
\bvolume{2}(\bissue{1}),
\bfpage{21}--\blpage{28}
(\byear{1997})
\doiurl{10.1080/10867651.1997.10487468}
\end{barticle}
\endbibitem

\bibitem[\protect\citeauthoryear{Haddadi and Belhabib}{2008}]{haddadi_use_2008}
\begin{barticle}
\bauthor{\bsnm{Haddadi}, \binits{H.}},
\bauthor{\bsnm{Belhabib}, \binits{S.}}:
\batitle{Use of rigid-body motion for the investigation and estimation of the
  measurement errors related to digital image correlation technique}.
\bjtitle{Optics and Lasers in Engineering}
\bvolume{46}(\bissue{2}),
\bfpage{185}--\blpage{196}
(\byear{2008})
\doiurl{10.1016/j.optlaseng.2007.05.008}
\end{barticle}
\endbibitem

\bibitem[\protect\citeauthoryear{Jones et~al.}{2025}]{jones_good_2025}
\begin{bbook}
\bauthor{\bsnm{Jones}, \binits{A.}},
\bauthor{\bsnm{{DiCecco}}, \binits{S.}},
\bauthor{\bsnm{Furmanski}, \binits{J.}},
\bauthor{\bsnm{Harmon}, \binits{B.}},
\bauthor{\bsnm{Koohbor}, \binits{B.}},
\bauthor{\bsnm{Mathieu}, \binits{F.}},
\bauthor{\bsnm{Blaysat}, \binits{B.}},
\bauthor{\bsnm{Coret}, \binits{M.}},
\bauthor{\bsnm{Hild}, \binits{F.}},
\bauthor{\bsnm{Lava}, \binits{P.}},
\bauthor{\bsnm{Passieux}, \binits{J.-C.}},
\bauthor{\bsnm{P{\'e}ri{\'e}}, \binits{J.-N.}},
\bauthor{\bsnm{R{\'e}thor{\'e}}, \binits{J.}},
\bauthor{\bsnm{Swiergiel}, \binits{N.}},
\bauthor{\bsnm{Tong}, \binits{Z.}},
\bauthor{\bsnm{Yang}, \binits{J.}}:
\bbtitle{A Good Practices Guide for Digital Image Correlation},
\bedition{2}nd edn.
\bpublisher{International Digital Image Correlation Society}, \blocation{???}
(\byear{2025}).
\doiurl{10.32720/idics/gpg.ed2} .
\burl{http://idics.org/guide/}
\end{bbook}
\endbibitem

\bibitem[\protect\citeauthoryear{Dick and Wakeling}{2018}]{dick_geometric_2018}
\begin{barticle}
\bauthor{\bsnm{Dick}, \binits{T.J.M.}},
\bauthor{\bsnm{Wakeling}, \binits{J.M.}}:
\batitle{Geometric models to explore mechanisms of dynamic shape change in
  skeletal muscle}.
\bjtitle{Royal Society Open Science}
\bvolume{5}(\bissue{5}),
\bfpage{172371}
(\byear{2018})
\doiurl{10.1098/rsos.172371}
\end{barticle}
\endbibitem

\bibitem[\protect\citeauthoryear{Ito et~al.}{2017}]{ito_dynamic_2017}
\begin{barticle}
\bauthor{\bsnm{Ito}, \binits{K.}},
\bauthor{\bsnm{Maeda}, \binits{K.}},
\bauthor{\bsnm{Fujiwara}, \binits{I.}},
\bauthor{\bsnm{Hosoda}, \binits{K.}},
\bauthor{\bsnm{Nagura}, \binits{T.}},
\bauthor{\bsnm{Lee}, \binits{T.}},
\bauthor{\bsnm{Ogihara}, \binits{N.}}:
\batitle{Dynamic measurement of surface strain distribution on the foot during
  walking}.
\bjtitle{Journal of the Mechanical Behavior of Biomedical Materials}
\bvolume{69},
\bfpage{249}--\blpage{256}
(\byear{2017})
\doiurl{10.1016/j.jmbbm.2016.12.009}
\end{barticle}
\endbibitem

\bibitem[\protect\citeauthoryear{Lee et~al.}{2024}]{lee_clinical_2024}
\begin{barticle}
\bauthor{\bsnm{Lee}, \binits{D.R.C.}},
\bauthor{\bsnm{Yang}, \binits{X.}},
\bauthor{\bsnm{Riccio-Ackerman}, \binits{F.}},
\bauthor{\bsnm{Alem{\'o}n}, \binits{B.}},
\bauthor{\bsnm{Ballesteros-Escamilla}, \binits{M.}},
\bauthor{\bsnm{Solav}, \binits{D.}},
\bauthor{\bsnm{Lipsitz}, \binits{S.R.}},
\bauthor{\bsnm{Moerman}, \binits{K.M.}},
\bauthor{\bsnm{Meyer}, \binits{C.I.}},
\bauthor{\bsnm{Jaeger}, \binits{A.M.}},
\bauthor{\bsnm{Huegel}, \binits{J.C.}},
\bauthor{\bsnm{Herr}, \binits{H.M.}}:
\batitle{A clinical comparison of a digital versus conventional design
  methodology for transtibial prosthetic interfaces}.
\bjtitle{Scientific Reports}
\bvolume{14}(\bissue{1}),
\bfpage{25833}
(\byear{2024})
\doiurl{10.1038/s41598-024-74504-3}
\end{barticle}
\endbibitem

\bibitem[\protect\citeauthoryear{Ngan et~al.}{2022}]{ngan_evaluating_2022}
\begin{barticle}
\bauthor{\bsnm{Ngan}, \binits{C.C.}},
\bauthor{\bsnm{Sivasambu}, \binits{H.}},
\bauthor{\bsnm{Ramdial}, \binits{S.}},
\bauthor{\bsnm{Andrysek}, \binits{J.}}:
\batitle{Evaluating the reliability of a shape capturing process for
  transradial residual limb using a non-contact scanner}.
\bjtitle{Sensors}
\bvolume{22}(\bissue{18}),
\bfpage{6863}
(\byear{2022})
\doiurl{10.3390/s22186863}
\end{barticle}
\endbibitem

\bibitem[\protect\citeauthoryear{Dickinson
  et~al.}{2017}]{dickinson_finite_2017}
\begin{barticle}
\bauthor{\bsnm{Dickinson}, \binits{A.S.}},
\bauthor{\bsnm{Steer}, \binits{J.W.}},
\bauthor{\bsnm{Worsley}, \binits{P.R.}}:
\batitle{Finite element analysis of the amputated lower limb: {A} systematic
  review and recommendations}.
\bjtitle{Medical Engineering \& Physics}
\bvolume{43},
\bfpage{1}--\blpage{18}
(\byear{2017})
\doiurl{10.1016/j.medengphy.2017.02.008}
\end{barticle}
\endbibitem

\bibitem[\protect\citeauthoryear{Shao et~al.}{2018}]{shao_camera_2018}
\begin{barticle}
\bauthor{\bsnm{Shao}, \binits{X.}},
\bauthor{\bsnm{Chen}, \binits{Z.}},
\bauthor{\bsnm{Dai}, \binits{X.}},
\bauthor{\bsnm{He}, \binits{X.}}:
\batitle{Camera array-based digital image correlation for high-resolution
  strain measurement}.
\bjtitle{Review of Scientific Instruments}
\bvolume{89}(\bissue{10}),
\bfpage{105110}
(\byear{2018})
\doiurl{10.1063/1.5050187}
\end{barticle}
\endbibitem

\bibitem[\protect\citeauthoryear{Solav et~al.}{2019}]{solav_framework_2019}
\begin{barticle}
\bauthor{\bsnm{Solav}, \binits{D.}},
\bauthor{\bsnm{Moerman}, \binits{K.M.}},
\bauthor{\bsnm{Jaeger}, \binits{A.M.}},
\bauthor{\bsnm{Herr}, \binits{H.M.}}:
\batitle{A {Framework} for {Measuring} the {Time}-{Varying} {Shape} and
  {Full}-{Field} {Deformation} of {Residual} {Limbs} {Using} 3-{D} {Digital}
  {Image} {Correlation}}.
\bjtitle{IEEE Transactions on Biomedical Engineering}
\bvolume{66}(\bissue{10}),
\bfpage{2740}--\blpage{2752}
(\byear{2019})
\doiurl{10.1109/TBME.2019.2895283}
\end{barticle}
\endbibitem

\bibitem[\protect\citeauthoryear{Chen et~al.}{2020}]{chen_vivo_2020}
\begin{barticle}
\bauthor{\bsnm{Chen}, \binits{B.}},
\bauthor{\bsnm{Genovese}, \binits{K.}},
\bauthor{\bsnm{Pan}, \binits{B.}}:
\batitle{In vivo panoramic human skin shape and deformation measurement using
  mirror-assisted multi-view digital image correlation}.
\bjtitle{Journal of the Mechanical Behavior of Biomedical Materials}
\bvolume{110},
\bfpage{103936}
(\byear{2020})
\doiurl{10.1016/j.jmbbm.2020.103936}
\end{barticle}
\endbibitem

\bibitem[\protect\citeauthoryear{Ge et~al.}{2021}]{ge_mirror-assisted_2021}
\begin{barticle}
\bauthor{\bsnm{Ge}, \binits{P.}},
\bauthor{\bsnm{Wang}, \binits{H.}},
\bauthor{\bsnm{Zhang}, \binits{Q.}},
\bauthor{\bsnm{Xie}, \binits{H.}},
\bauthor{\bsnm{Wang}, \binits{Y.}}:
\batitle{Mirror-assisted multiview {DIC} for 360$^{\circ}$ panoramic large
  deformation measurement}.
\bjtitle{Optics and Lasers in Engineering}
\bvolume{146},
\bfpage{106673}
(\byear{2021})
\doiurl{10.1016/j.optlaseng.2021.106673}
\end{barticle}
\endbibitem

\bibitem[\protect\citeauthoryear{Surlis}{2026}]{panoptes_2026}
\begin{botherref}
\oauthor{\bsnm{Surlis}, \binits{R.}}:
rolandsurlis/{Panoptes}: v1.0.0
(2026).
\doiurl{10.5281/zenodo.21645375} .
\url{https://zenodo.org/records/21645375}
\end{botherref}
\endbibitem

\bibitem[\protect\citeauthoryear{{The MathWorks Inc.}}{2024}]{VisionToolbox}
\begin{botherref}
\oauthor{\bsnm{{The MathWorks Inc.}}}:
Computer Vision Toolbox version: {R2024a}.
The MathWorks Inc., Natick, Massachusetts, United States
(2024).
\url{https://www.mathworks.com/products/computer-vision.html}
\end{botherref}
\endbibitem

\bibitem[\protect\citeauthoryear{Abdel-Aziz and
  Karara}{2015}]{abdel-aziz_direct_2015}
\begin{barticle}
\bauthor{\bsnm{Abdel-Aziz}, \binits{Y.I.}},
\bauthor{\bsnm{Karara}, \binits{H.M.}}:
\batitle{Direct linear transformation from comparator coordinates into object
  space coordinates in close-range photogrammetry}.
\bjtitle{Photogrammetric Engineering \& Remote Sensing}
\bvolume{81}(\bissue{2}),
\bfpage{103}--\blpage{107}
(\byear{2015})
\doiurl{10.14358/PERS.81.2.103}
\end{barticle}
\endbibitem

\bibitem[\protect\citeauthoryear{Surlis et~al.}{2026}]{surlis_3d_2026}
\begin{barticle}
\bauthor{\bsnm{Surlis}, \binits{R.}},
\bauthor{\bsnm{Carr}, \binits{P.J.}},
\bauthor{\bsnm{Moerman}, \binits{K.}}:
\batitle{A {3D} digital image correlation framework for skin strain analysis
  with application to the peripheral intravenous catheter interface}.
\bjtitle{Journal of the Mechanical Behavior of Biomedical Materials}
\bvolume{181},
\bfpage{107520}
(\byear{2026})
\doiurl{10.1016/j.jmbbm.2026.107520}
\end{barticle}
\endbibitem

\bibitem[\protect\citeauthoryear{VandenHeuvel}{2024a}]{vandenheuvel_delaunaytriangulationjl_2024}
\begin{barticle}
\bauthor{\bsnm{VandenHeuvel}, \binits{D.J.}}:
\batitle{{DelaunayTriangulation}.jl: {A} {Julia} package for {Delaunay}
  triangulations and {Voronoi} tessellations in the plane}.
\bjtitle{Journal of Open Source Software}
\bvolume{9}(\bissue{101}),
\bfpage{7174}
(\byear{2024})
\doiurl{10.21105/joss.07174} .
Accessed 2026-09-03
\end{barticle}
\endbibitem

\bibitem[\protect\citeauthoryear{VandenHeuvel}{2024b}]{vandenheuvel_naturalneighboursjl_2024}
\begin{botherref}
\oauthor{\bsnm{VandenHeuvel}, \binits{D.J.}}:
{NaturalNeighbours}.jl
(2024)
\doiurl{10.5281/zenodo.12683284} .
Accessed 2026-09-03
\end{botherref}
\endbibitem

\bibitem[\protect\citeauthoryear{Lévy and
  Bonneel}{2013}]{levy_variational_2013}
\begin{bchapter}
\bauthor{\bsnm{Lévy}, \binits{B.}},
\bauthor{\bsnm{Bonneel}, \binits{N.}}:
\bctitle{Variational {Anisotropic} {Surface} {Meshing} with {Voronoi}
  {Parallel} {Linear} {Enumeration}}.
In: \beditor{\bsnm{Jiao}, \binits{X.}},
\beditor{\bsnm{Weill}, \binits{J.-C.}} (eds.)
\bbtitle{Proceedings of the 21st {International} {Meshing} {Roundtable}},
pp. \bfpage{349}--\blpage{366}.
\bpublisher{Springer},
\blocation{Berlin, Heidelberg}
(\byear{2013}).
\doiurl{10.1007/978-3-642-33573-0_21}
\end{bchapter}
\endbibitem

\bibitem[\protect\citeauthoryear{Moerman}{2026}]{moerman_geogramjl_2026}
\begin{botherref}
\oauthor{\bsnm{Moerman}, \binits{K.M.}}:
Geogram.jl: {A} basic {Julia} wrapper for the {Geogram} library.
Zenodo
(2026).
\doiurl{10.5281/zenodo.20930427} .
\url{https://doi.org/10.5281/zenodo.20930427}
\end{botherref}
\endbibitem

\bibitem[\protect\citeauthoryear{Besl and McKay}{1992}]{besl_method_1992}
\begin{bchapter}
\bauthor{\bsnm{Besl}, \binits{P.J.}},
\bauthor{\bsnm{McKay}, \binits{N.D.}}:
\bctitle{Method for registration of 3-{D} shapes}.
In: \bbtitle{Sensor Fusion {IV}: Control Paradigms and Data Structures},
vol. \bseriesno{1611},
pp. \bfpage{586}--\blpage{606}
(\byear{1992}).
\doiurl{10.1117/12.57955}
\end{bchapter}
\endbibitem

\bibitem[\protect\citeauthoryear{Moerman}{2025}]{moerman_fleckitjl_2025}
\begin{botherref}
\oauthor{\bsnm{Moerman}, \binits{K.M.}}:
Fleckit.jl: A {Julia} package to generate speckled images for digital image
  correlation research
(2025).
\doiurl{10.5281/zenodo.17521825} .
\url{https://zenodo.org/records/17521825}
\end{botherref}
\endbibitem

\bibitem[\protect\citeauthoryear{Reu}{2014}]{reu_all_2014}
\begin{barticle}
\bauthor{\bsnm{Reu}, \binits{P.}}:
\batitle{All about speckles: {S}peckle size measurement}.
\bjtitle{Experimental Techniques}
\bvolume{38}(\bissue{6}),
\bfpage{1}--\blpage{2}
(\byear{2014})
\doiurl{10.1111/ext.12110}
\end{barticle}
\endbibitem

\bibitem[\protect\citeauthoryear{Reu}{2015}]{reu_speckle_density_2015}
\begin{barticle}
\bauthor{\bsnm{Reu}, \binits{P.}}:
\batitle{All about speckles: {S}peckle density}.
\bjtitle{Experimental Techniques}
\bvolume{39}(\bissue{3}),
\bfpage{1}--\blpage{2}
(\byear{2015})
\doiurl{10.1111/ext.12161}
\end{barticle}
\endbibitem

\bibitem[\protect\citeauthoryear{Kelp et~al.}{2024}]{kelp_effects_2024}
\begin{barticle}
\bauthor{\bsnm{Kelp}, \binits{N.Y.}},
\bauthor{\bsnm{Tucker}, \binits{K.}},
\bauthor{\bsnm{Hug}, \binits{F.}},
\bauthor{\bsnm{Dick}, \binits{T.J.M.}}:
\batitle{Effects of altered contractile environment on muscle shape change in
  the human triceps surae}.
\bjtitle{Journal of Experimental Biology}
\bvolume{227}(\bissue{23}),
\bfpage{248118}
(\byear{2024})
\doiurl{10.1242/jeb.248118}
\end{barticle}
\endbibitem

\bibitem[\protect\citeauthoryear{Dickinson
  et~al.}{2016}]{dickinson_registering_2016}
\begin{barticle}
\bauthor{\bsnm{Dickinson}, \binits{A.S.}},
\bauthor{\bsnm{Steer}, \binits{J.W.}},
\bauthor{\bsnm{Woods}, \binits{C.J.}},
\bauthor{\bsnm{Worsley}, \binits{P.R.}}:
\batitle{Registering a methodology for imaging and analysis of residual-limb
  shape after transtibial amputation}.
\bjtitle{Journal of Rehabilitation Research and Development}
\bvolume{53}(\bissue{2}),
\bfpage{207}--\blpage{218}
(\byear{2016})
\doiurl{10.1682/JRRD.2014.10.0272}
\end{barticle}
\endbibitem

\bibitem[\protect\citeauthoryear{Shao et~al.}{2018}]{shao_experimental_2018}
\begin{barticle}
\bauthor{\bsnm{Shao}, \binits{X.}},
\bauthor{\bsnm{Zhu}, \binits{F.}},
\bauthor{\bsnm{Su}, \binits{Z.}},
\bauthor{\bsnm{Dai}, \binits{X.}},
\bauthor{\bsnm{Chen}, \binits{Z.}},
\bauthor{\bsnm{He}, \binits{X.}}:
\batitle{Experimental investigation of strain errors in stereo-digital image
  correlation due to camera calibration}.
\bjtitle{Optical Engineering}
\bvolume{57}(\bissue{3}),
\bfpage{034102}
(\byear{2018})
\doiurl{10.1117/1.OE.57.3.034102}
\end{barticle}
\endbibitem

\bibitem[\protect\citeauthoryear{Solav and
  Silverstein}{2022}]{solav_duodic_2022}
\begin{barticle}
\bauthor{\bsnm{Solav}, \binits{D.}},
\bauthor{\bsnm{Silverstein}, \binits{A.}}:
\batitle{{DuoDIC}: {3D} digital image correlation in {MATLAB}}.
\bjtitle{Journal of Open Source Software}
\bvolume{7}(\bissue{74}),
\bfpage{4279}
(\byear{2022})
\doiurl{10.21105/joss.04279}
\end{barticle}
\endbibitem

\bibitem[\protect\citeauthoryear{Walters
  et~al.}{2024}]{walters_smartphone_2024}
\begin{barticle}
\bauthor{\bsnm{Walters}, \binits{S.}},
\bauthor{\bsnm{Metcalfe}, \binits{B.}},
\bauthor{\bsnm{Twiste}, \binits{M.}},
\bauthor{\bsnm{Seminati}, \binits{E.}},
\bauthor{\bsnm{Bailey}, \binits{N.Y.}}:
\batitle{Smartphone scanning is a reliable and accurate alternative to
  contemporary residual limb measurement techniques}.
\bjtitle{PLOS ONE}
\bvolume{19}(\bissue{12}),
\bfpage{0313542}
(\byear{2024})
\doiurl{10.1371/journal.pone.0313542}
\end{barticle}
\endbibitem

\bibitem[\protect\citeauthoryear{Seminati et~al.}{2017}]{Seminati2017ArtecEva}
\begin{barticle}
\bauthor{\bsnm{Seminati}, \binits{E.}},
\bauthor{\bsnm{Canepa~Talamas}, \binits{D.}},
\bauthor{\bsnm{Young}, \binits{M.}},
\bauthor{\bsnm{Twiste}, \binits{M.}},
\bauthor{\bsnm{Dhokia}, \binits{V.}},
\bauthor{\bsnm{Bilzon}, \binits{J.L.J.}}:
\batitle{Validity and reliability of a novel {3D} scanner for assessment of the
  shape and volume of amputees' residual limb models}.
\bjtitle{PLOS ONE}
\bvolume{12}(\bissue{9}),
\bfpage{0184498}
(\byear{2017})
\doiurl{10.1371/journal.pone.0184498}
\end{barticle}
\endbibitem

\bibitem[\protect\citeauthoryear{Dickinson
  et~al.}{2022}]{Dickinson2022Scanning}
\begin{barticle}
\bauthor{\bsnm{Dickinson}, \binits{A.S.}},
\bauthor{\bsnm{Donovan-Hall}, \binits{M.K.}},
\bauthor{\bsnm{Kheng}, \binits{S.}},
\bauthor{\bsnm{Bou}, \binits{K.}},
\bauthor{\bsnm{Tech}, \binits{A.}},
\bauthor{\bsnm{Steer}, \binits{J.W.}},
\bauthor{\bsnm{Metcalf}, \binits{C.D.}},
\bauthor{\bsnm{Worsley}, \binits{P.R.}}:
\batitle{Selecting appropriate {3D} scanning technologies for prosthetic socket
  design and transtibial residual limb shape characterization}.
\bjtitle{JPO: Journal of Prosthetics and Orthotics}
\bvolume{34}(\bissue{1}),
\bfpage{33}--\blpage{43}
(\byear{2022})
\doiurl{10.1097/JPO.0000000000000350}
\end{barticle}
\endbibitem

\bibitem[\protect\citeauthoryear{Sunderland
  et~al.}{2025}]{sunderland_openlimbtt_2025}
\begin{barticle}
\bauthor{\bsnm{Sunderland}, \binits{F.}},
\bauthor{\bsnm{Sobey}, \binits{A.}},
\bauthor{\bsnm{Bramley}, \binits{J.}},
\bauthor{\bsnm{Steer}, \binits{J.}},
\bauthor{\bsnm{Al-Dirini}, \binits{R.}},
\bauthor{\bsnm{Metcalf}, \binits{C.}},
\bauthor{\bsnm{Toderita}, \binits{D.}},
\bauthor{\bsnm{Bull}, \binits{A.}},
\bauthor{\bsnm{Ding}, \binits{Z.}},
\bauthor{\bsnm{Henson}, \binits{D.}},
\bauthor{\bsnm{{the OpenLimb Group}}},
\bauthor{\bsnm{Worsley}, \binits{P.}},
\bauthor{\bsnm{Dickinson}, \binits{A.}}:
\batitle{{OpenLimbTT}, a transtibial residual limb shape model for prosthetics
  simulation and design: creating a statistical anatomic model using sparse
  data}.
\bjtitle{Data-Centric Engineering}
\bvolume{6},
\bfpage{39}
(\byear{2025})
\doiurl{10.1017/dce.2025.10019}
\end{barticle}
\endbibitem

\bibitem[\protect\citeauthoryear{Kersten
  et~al.}{2024}]{kersten_development_2024}
\begin{barticle}
\bauthor{\bsnm{Kersten}, \binits{T.P.}},
\bauthor{\bsnm{Timm}, \binits{F.}},
\bauthor{\bsnm{Zobel}, \binits{K.}}:
\batitle{Development of a photogrammetric {3D} measurement system for small
  objects using {Raspberry} {Pi} cameras as low-cost sensors}.
\bjtitle{The International Archives of the Photogrammetry, Remote Sensing and
  Spatial Information Sciences}
\bvolume{XLVIII-2-W8-2024},
\bfpage{219}--\blpage{225}
(\byear{2024})
\doiurl{10.5194/isprs-archives-XLVIII-2-W8-2024-219-2024}
\end{barticle}
\endbibitem

\bibitem[\protect\citeauthoryear{Maiti et~al.}{2016}]{maiti_vivo_2016}
\begin{barticle}
\bauthor{\bsnm{Maiti}, \binits{R.}},
\bauthor{\bsnm{Gerhardt}, \binits{L.-C.}},
\bauthor{\bsnm{Lee}, \binits{Z.S.}},
\bauthor{\bsnm{Byers}, \binits{R.A.}},
\bauthor{\bsnm{Woods}, \binits{D.}},
\bauthor{\bsnm{Sanz-Herrera}, \binits{J.A.}},
\bauthor{\bsnm{Franklin}, \binits{S.E.}},
\bauthor{\bsnm{Lewis}, \binits{R.}},
\bauthor{\bsnm{Matcher}, \binits{S.J.}},
\bauthor{\bsnm{Carr{\'e}}, \binits{M.J.}}:
\batitle{In vivo measurement of skin surface strain and sub-surface layer
  deformation induced by natural tissue stretching}.
\bjtitle{Journal of the Mechanical Behavior of Biomedical Materials}
\bvolume{62},
\bfpage{556}--\blpage{569}
(\byear{2016})
\doiurl{10.1016/j.jmbbm.2016.05.035}
\end{barticle}
\endbibitem

\bibitem[\protect\citeauthoryear{Obropta and
  Newman}{2015}]{obropta_comparison_2015}
\begin{bchapter}
\bauthor{\bsnm{Obropta}, \binits{E.W.}},
\bauthor{\bsnm{Newman}, \binits{D.J.}}:
\bctitle{A comparison of human skin strain fields of the elbow joint for
  mechanical counter pressure space suit development}.
In: \bbtitle{2015 {IEEE} Aerospace Conference},
pp. \bfpage{1}--\blpage{9}
(\byear{2015}).
\doiurl{10.1109/AERO.2015.7119176}
\end{bchapter}
\endbibitem

\end{thebibliography}

\end{document}